\documentclass[compsoc,conference,a4paper,10pt,times]{IEEEtran}
\usepackage{tabularx}
\usepackage{mathtools}
\usepackage{adjustbox}
\usepackage{cuted}
\usepackage[table,dvipsnames]{xcolor}
\newcolumntype{Y}{>{\raggedright\arraybackslash}X}

\usepackage{float}
\usepackage{fancyvrb}
\usepackage{comment}
\usepackage{enumitem}
\usepackage{xspace}
\usepackage{multirow,multicol}
\usepackage{tcolorbox}
\tcbuselibrary{skins,breakable}
\usepackage{circledsteps}
\tcbuselibrary{listingsutf8}
\usepackage{fvextra}
\makeatletter
\def\PYG@reset{\let\PYG@it=\relax \let\PYG@bf=\relax%
    \let\PYG@ul=\relax \let\PYG@tc=\relax%
    \let\PYG@bc=\relax \let\PYG@ff=\relax}
\def\PYG@tok#1{\csname PYG@tok@#1\endcsname}
\def\PYG@toks#1+{\ifx\relax#1\empty\else%
    \PYG@tok{#1}\expandafter\PYG@toks\fi}
\def\PYG@do#1{\PYG@bc{\PYG@tc{\PYG@ul{%
    \PYG@it{\PYG@bf{\PYG@ff{#1}}}}}}}
\def\PYG#1#2{\PYG@reset\PYG@toks#1+\relax+\PYG@do{#2}}

\@namedef{PYG@tok@w}{\def\PYG@tc##1{\textcolor[rgb]{0.73,0.73,0.73}{##1}}}
\@namedef{PYG@tok@c}{\let\PYG@it=\textit\def\PYG@tc##1{\textcolor[rgb]{0.24,0.48,0.48}{##1}}}
\@namedef{PYG@tok@cp}{\def\PYG@tc##1{\textcolor[rgb]{0.61,0.40,0.00}{##1}}}
\@namedef{PYG@tok@k}{\let\PYG@bf=\textbf\def\PYG@tc##1{\textcolor[rgb]{0.00,0.50,0.00}{##1}}}
\@namedef{PYG@tok@kp}{\def\PYG@tc##1{\textcolor[rgb]{0.00,0.50,0.00}{##1}}}
\@namedef{PYG@tok@kt}{\def\PYG@tc##1{\textcolor[rgb]{0.69,0.00,0.25}{##1}}}
\@namedef{PYG@tok@o}{\def\PYG@tc##1{\textcolor[rgb]{0.40,0.40,0.40}{##1}}}
\@namedef{PYG@tok@ow}{\let\PYG@bf=\textbf\def\PYG@tc##1{\textcolor[rgb]{0.67,0.13,1.00}{##1}}}
\@namedef{PYG@tok@nb}{\def\PYG@tc##1{\textcolor[rgb]{0.00,0.50,0.00}{##1}}}
\@namedef{PYG@tok@nf}{\def\PYG@tc##1{\textcolor[rgb]{0.00,0.00,1.00}{##1}}}
\@namedef{PYG@tok@nc}{\let\PYG@bf=\textbf\def\PYG@tc##1{\textcolor[rgb]{0.00,0.00,1.00}{##1}}}
\@namedef{PYG@tok@nn}{\let\PYG@bf=\textbf\def\PYG@tc##1{\textcolor[rgb]{0.00,0.00,1.00}{##1}}}
\@namedef{PYG@tok@ne}{\let\PYG@bf=\textbf\def\PYG@tc##1{\textcolor[rgb]{0.80,0.25,0.22}{##1}}}
\@namedef{PYG@tok@nv}{\def\PYG@tc##1{\textcolor[rgb]{0.10,0.09,0.49}{##1}}}
\@namedef{PYG@tok@no}{\def\PYG@tc##1{\textcolor[rgb]{0.53,0.00,0.00}{##1}}}
\@namedef{PYG@tok@nl}{\def\PYG@tc##1{\textcolor[rgb]{0.46,0.46,0.00}{##1}}}
\@namedef{PYG@tok@ni}{\let\PYG@bf=\textbf\def\PYG@tc##1{\textcolor[rgb]{0.44,0.44,0.44}{##1}}}
\@namedef{PYG@tok@na}{\def\PYG@tc##1{\textcolor[rgb]{0.41,0.47,0.13}{##1}}}
\@namedef{PYG@tok@nt}{\let\PYG@bf=\textbf\def\PYG@tc##1{\textcolor[rgb]{0.00,0.50,0.00}{##1}}}
\@namedef{PYG@tok@nd}{\def\PYG@tc##1{\textcolor[rgb]{0.67,0.13,1.00}{##1}}}
\@namedef{PYG@tok@s}{\def\PYG@tc##1{\textcolor[rgb]{0.73,0.13,0.13}{##1}}}
\@namedef{PYG@tok@sd}{\let\PYG@it=\textit\def\PYG@tc##1{\textcolor[rgb]{0.73,0.13,0.13}{##1}}}
\@namedef{PYG@tok@si}{\let\PYG@bf=\textbf\def\PYG@tc##1{\textcolor[rgb]{0.64,0.35,0.47}{##1}}}
\@namedef{PYG@tok@se}{\let\PYG@bf=\textbf\def\PYG@tc##1{\textcolor[rgb]{0.67,0.36,0.12}{##1}}}
\@namedef{PYG@tok@sr}{\def\PYG@tc##1{\textcolor[rgb]{0.64,0.35,0.47}{##1}}}
\@namedef{PYG@tok@ss}{\def\PYG@tc##1{\textcolor[rgb]{0.10,0.09,0.49}{##1}}}
\@namedef{PYG@tok@sx}{\def\PYG@tc##1{\textcolor[rgb]{0.00,0.50,0.00}{##1}}}
\@namedef{PYG@tok@m}{\def\PYG@tc##1{\textcolor[rgb]{0.40,0.40,0.40}{##1}}}
\@namedef{PYG@tok@gh}{\let\PYG@bf=\textbf\def\PYG@tc##1{\textcolor[rgb]{0.00,0.00,0.50}{##1}}}
\@namedef{PYG@tok@gu}{\let\PYG@bf=\textbf\def\PYG@tc##1{\textcolor[rgb]{0.50,0.00,0.50}{##1}}}
\@namedef{PYG@tok@gd}{\def\PYG@tc##1{\textcolor[rgb]{0.63,0.00,0.00}{##1}}}
\@namedef{PYG@tok@gi}{\def\PYG@tc##1{\textcolor[rgb]{0.00,0.52,0.00}{##1}}}
\@namedef{PYG@tok@gr}{\def\PYG@tc##1{\textcolor[rgb]{0.89,0.00,0.00}{##1}}}
\@namedef{PYG@tok@ge}{\let\PYG@it=\textit}
\@namedef{PYG@tok@gs}{\let\PYG@bf=\textbf}
\@namedef{PYG@tok@ges}{\let\PYG@bf=\textbf\let\PYG@it=\textit}
\@namedef{PYG@tok@gp}{\let\PYG@bf=\textbf\def\PYG@tc##1{\textcolor[rgb]{0.00,0.00,0.50}{##1}}}
\@namedef{PYG@tok@go}{\def\PYG@tc##1{\textcolor[rgb]{0.44,0.44,0.44}{##1}}}
\@namedef{PYG@tok@gt}{\def\PYG@tc##1{\textcolor[rgb]{0.00,0.27,0.87}{##1}}}
\@namedef{PYG@tok@err}{\def\PYG@bc##1{{\setlength{\fboxsep}{\string -\fboxrule}\fcolorbox[rgb]{1.00,0.00,0.00}{1,1,1}{\strut ##1}}}}
\@namedef{PYG@tok@kc}{\let\PYG@bf=\textbf\def\PYG@tc##1{\textcolor[rgb]{0.00,0.50,0.00}{##1}}}
\@namedef{PYG@tok@kd}{\let\PYG@bf=\textbf\def\PYG@tc##1{\textcolor[rgb]{0.00,0.50,0.00}{##1}}}
\@namedef{PYG@tok@kn}{\let\PYG@bf=\textbf\def\PYG@tc##1{\textcolor[rgb]{0.00,0.50,0.00}{##1}}}
\@namedef{PYG@tok@kr}{\let\PYG@bf=\textbf\def\PYG@tc##1{\textcolor[rgb]{0.00,0.50,0.00}{##1}}}
\@namedef{PYG@tok@bp}{\def\PYG@tc##1{\textcolor[rgb]{0.00,0.50,0.00}{##1}}}
\@namedef{PYG@tok@fm}{\def\PYG@tc##1{\textcolor[rgb]{0.00,0.00,1.00}{##1}}}
\@namedef{PYG@tok@vc}{\def\PYG@tc##1{\textcolor[rgb]{0.10,0.09,0.49}{##1}}}
\@namedef{PYG@tok@vg}{\def\PYG@tc##1{\textcolor[rgb]{0.10,0.09,0.49}{##1}}}
\@namedef{PYG@tok@vi}{\def\PYG@tc##1{\textcolor[rgb]{0.10,0.09,0.49}{##1}}}
\@namedef{PYG@tok@vm}{\def\PYG@tc##1{\textcolor[rgb]{0.10,0.09,0.49}{##1}}}
\@namedef{PYG@tok@sa}{\def\PYG@tc##1{\textcolor[rgb]{0.73,0.13,0.13}{##1}}}
\@namedef{PYG@tok@sb}{\def\PYG@tc##1{\textcolor[rgb]{0.73,0.13,0.13}{##1}}}
\@namedef{PYG@tok@sc}{\def\PYG@tc##1{\textcolor[rgb]{0.73,0.13,0.13}{##1}}}
\@namedef{PYG@tok@dl}{\def\PYG@tc##1{\textcolor[rgb]{0.73,0.13,0.13}{##1}}}
\@namedef{PYG@tok@s2}{\def\PYG@tc##1{\textcolor[rgb]{0.73,0.13,0.13}{##1}}}
\@namedef{PYG@tok@sh}{\def\PYG@tc##1{\textcolor[rgb]{0.73,0.13,0.13}{##1}}}
\@namedef{PYG@tok@s1}{\def\PYG@tc##1{\textcolor[rgb]{0.73,0.13,0.13}{##1}}}
\@namedef{PYG@tok@mb}{\def\PYG@tc##1{\textcolor[rgb]{0.40,0.40,0.40}{##1}}}
\@namedef{PYG@tok@mf}{\def\PYG@tc##1{\textcolor[rgb]{0.40,0.40,0.40}{##1}}}
\@namedef{PYG@tok@mh}{\def\PYG@tc##1{\textcolor[rgb]{0.40,0.40,0.40}{##1}}}
\@namedef{PYG@tok@mi}{\def\PYG@tc##1{\textcolor[rgb]{0.40,0.40,0.40}{##1}}}
\@namedef{PYG@tok@il}{\def\PYG@tc##1{\textcolor[rgb]{0.40,0.40,0.40}{##1}}}
\@namedef{PYG@tok@mo}{\def\PYG@tc##1{\textcolor[rgb]{0.40,0.40,0.40}{##1}}}
\@namedef{PYG@tok@ch}{\let\PYG@it=\textit\def\PYG@tc##1{\textcolor[rgb]{0.24,0.48,0.48}{##1}}}
\@namedef{PYG@tok@cm}{\let\PYG@it=\textit\def\PYG@tc##1{\textcolor[rgb]{0.24,0.48,0.48}{##1}}}
\@namedef{PYG@tok@cpf}{\let\PYG@it=\textit\def\PYG@tc##1{\textcolor[rgb]{0.24,0.48,0.48}{##1}}}
\@namedef{PYG@tok@c1}{\let\PYG@it=\textit\def\PYG@tc##1{\textcolor[rgb]{0.24,0.48,0.48}{##1}}}
\@namedef{PYG@tok@cs}{\let\PYG@it=\textit\def\PYG@tc##1{\textcolor[rgb]{0.24,0.48,0.48}{##1}}}

\def\PYGZbs{\char`\\}
\def\PYGZus{\char`\_}

\def\PYGZdl{\char`\$}
\def\PYGZhy{\char`\-}

\def\PYGZdq{\char`\"}

\makeatother
\def\PYGZhy{\mbox{-}}
\newenvironment{ShellListing}{\VerbatimPygments{\PYG}{\PYG}}{}
\usepackage[T1]{fontenc}
\usepackage{cite}            
\usepackage{booktabs}        
\usepackage{array}
\usepackage{listings}        
\usepackage{graphicx}        
\usepackage{svg}
\usepackage{algorithm}
\usepackage{algpseudocode}  
\usepackage{longtable}
\usepackage{pifont}
\usepackage{amsmath}
\usepackage{amssymb}
\usepackage{algorithmicx}
\usepackage{tikz}
\usepackage{pgfplots}
\pgfplotsset{compat=1.18}
\usepgfplotslibrary{groupplots}
\usepgfplotslibrary{polar}

\usetikzlibrary{arrows.meta,positioning,fit,backgrounds,shapes.multipart}
\usepackage{xurl}
\usepackage{hyperref}
\usepackage{bookmark}

\AtBeginDocument{%
  }

\definecolor{limegreen}{HTML}{97c65a}
\definecolor{brickred}{HTML}{b92622}
\definecolor{midnightblue}{HTML}{005c7f}

\newcommand{\cmark}{\textcolor{green!60!black}{\ding{51}}} 
\newcommand{\xmark}{\textcolor{red!70!black}{\ding{55}}}   

\newcolumntype{C}{>{\centering\arraybackslash}X}

\begin{document}

\title{ShellSleuth: A Pipeline and Dataset for Command Line Behavior Analysis}

\author{
  \IEEEauthorblockN{Sergio Valderrama, Taya Ambrose, Sebastian Castro, Nancy Lau, 
    Graham Klingler, and Alvaro A. Cardenas}
  \IEEEauthorblockA{
    Department of Computer Science\\
    University of California, Santa Cruz\\
    Santa Cruz, CA, USA\\
    \{sevalder, tjambros, scastro, najilau, gklingle, alacarde\}@ucsc.edu
  }
}
\maketitle
\begin{abstract}

Command line interface (CLI) traces provide an auditable record of system activity. Interpreting their intent and detecting malicious behavior is important for intrusion detection and monitoring shell activity, including the emerging security requirements for Computer Using Agents (CUAs). However, existing emulation frameworks and corpora often have inconsistent labels, limited context, and lack benchmark-ready standards. To address these challenges, we present ShellSleuth, a dataset, a classification pipeline, and a benchmark for ATT\&CK-grounded classification of command-line behavior.

ShellSleuth contributes (1) a curated dataset that aggregates heterogeneous CLI sources, normalizes and deduplicates entries, and adds contextual metadata with intent descriptions; (2) a modular classification pipeline that converts shell commands into natural-language descriptions, retrieves candidate ATT\&CK techniques from a structured knowledge base, and outputs a label with confidence, risk score, and rationale; and (3) ShellSleuth-Bench, an annotated evaluation suite with standardized scoring for reproducible model comparison. 

\end{abstract}

\section{Introduction}

Monitoring command line activity is essential to modern system security as it exposes how users, malware, and now autonomous Computer Using Agents (CUAs) interact with operating systems and critical user information. Detecting malicious activity from the command line is difficult because many commands have administrative and adversarial purposes, depending on the context. For example, commands such as \texttt{whoami}, \texttt{tar}, or \texttt{curl} are  used by administrators for system operation, but they are also common in reconnaissance and exfiltration activities. This ambiguity makes simple benign vs. malicious classifications insufficient for reliable security monitoring. Shell monitoring requires an understanding of the intent behind the command's context and parameters.
 
A single command is not useful in isolation (e.g., \texttt{whoami} or \texttt{tar} says nothing), but a sequence of commands labeled as \emph{discovery}, followed by \emph{credential access}, and then followed by \emph{privilege escalation} creates enough evidence to analyze in depth, even when every command seems benign. To generate a common language for behavioral chains based on individual commands, defenders need a consistent way to describe this intent. The MITRE ATT\&CK framework~\cite{ATTACKSite} provides a common language that classifies attacker behavior into \emph{tactics} (the \emph{why}) and \emph{techniques} and \emph{sub-techniques} (the \emph{how}). ATT\&CK labels help analysts connect command activity to other telemetry and attack patterns within existing SOC workflows. ATT\&CK technique labels describe command-level behaviors and help analysts relate them to sequences of actions.

Developing reliable tools and testing them for this behavioral analysis requires a large, consistently annotated dataset of shell commands. We argue that scale matters because the same ATT\&CK behavior can be expressed through different utilities, shell constructs, and platforms, while small changes in arguments can change what a command does. Annotations must capture these distinctions so that researchers can develop and evaluate methods across diverse command behaviors. Providing this foundation for shell security research requires addressing three related problems:

\emph{First, the data problem:} A bottleneck for machine learning is dataset quality (especially label noise and inconsistent annotation)~\cite{northcutt2021pervasive}. For CLI analysis, we lack high-quality datasets that provide shell commands with reliable descriptions. Current public datasets include meaningful examples but are often inconsistently labeled or limited in scope. For example, Atomic Red Team~\cite{atomicred2024} and Metta~\cite{metta2024} provide executable examples but are small and often use inconsistent ATT\&CK labels, while larger datasets like CyPHER~\cite{cypher2024} lack ATT\&CK annotations. Furthermore, existing datasets are usually incompatible; their schemas are different, some techniques are covered unevenly, or they don't label at the sub-technique level, if there is any ATT\&CK classification. Labels themselves are also unreliable: Northcutt et al.\cite{northcutt2021pervasive} and Arp et al.~\cite{arp2022dosdonts} show that this kind of noise measurably hurts downstream classifiers. 

\emph{Second, the intent grounding problem:} Existing approaches either reduce the task to binary malicious/benign detection or rely on flat similarity mappings. Zhang et al.~\cite{zhang2025powerastnn} use abstract syntax trees to
classify PowerShell scripts as benign or malicious, while RACONTEUR~\cite{raconteur2024} maps commands to ATT\&CK techniques using embedding similarity between explanations and technique descriptions. By analyzing only the similarity, it is hard to distinguish between related sub-techniques and the link between command features and their assigned labels (See Appendix~\ref{subsec:rag_effect}). 

\emph{Third, the evaluation problem:} Using LLMs as part of a system creates a problem if the evaluation dataset is based on public datasets because they are likely used for LLM pretraining, increasing the risk of memorization~\cite{balloccu2024leak}. For example, RACONTEUR evaluates on the public Metta dataset, available since 2018, which is likely used as training data. Therefore, we need to create a new evaluation dataset that is not part of the intent labeling problem. 

\noindent\textbf{Contributions.} We present \textbf{ShellSleuth} as three artifacts that map directly to the three gaps. Our main contribution is the large scale labeled dataset of diverse shell activity, followed by an automated labeling pipeline, which is how we built the dataset; and finally, the manually annotated benchmark, which is how we evaluate the pipeline.

\begin{enumerate}[leftmargin=*,topsep=2pt,itemsep=2pt]
    \item \textbf{ShellSleuth Dataset (addresses the data problem).} A large-scale, normalized silver-standard corpus of \textbf{64{,}132 command blocks} labeled with ATT\&CK (sub)techniques, enriched with intent descriptions, risk scores, and structural metadata. To our knowledge this is the first public command-level dataset at this scale with sub-technique granularity, more than an order of magnitude larger than the union of Atomic Red Team~\cite{atomicred2024}, Metta~\cite{metta2024}, ThreatActorProcedures~\cite{tap2024}, and LOLBAS~\cite{lolbas2024}, and uniformly labeled.

    \item \textbf{ShellSleuth Pipeline (addresses the intent grounding problem).} 
    Unlike prior systems that depend on fine-tuned, static models, \emph{ShellSleuth} is model-agnostic and benefits from advances in new language models.
This flexibility allows the same framework to operate in two modes—using lightweight models for faster analysis or higher-capacity models to generate silver-standard labels.

    \item \textbf{ShellSleuth-Bench (addresses the evaluation problem).} A 200-command, human-validated benchmark that measures how accurately models assign ATT\&CK techniques to ambiguous commands while reducing memorization risk.
\end{enumerate}

Together, these contributions provide a dataset for intent analysis of commands and allows the downstream of different research programs such as detection, reasoning, and safe action authorization in CUA.

\section{Background \& Related Work}
\label{sec:background}

\subsection{CLI Corpora and Emulation Resources}
\label{CLI Corpora}
A diverse ecosystem of community and research assets supports ATT\&CK-grounded analysis at the command or script level. These resources vary in scope, fidelity, and annotation quality, spanning adversary emulation frameworks, curated exemplars, and large-scale corpora.

\textbf{Adversary emulation frameworks} such as \emph{Atomic Red Team} (ART) \cite{atomicred2024} and \emph{Metta} \cite{metta2024} provide runnable, ATT\&CK-mapped procedures for Windows, macOS, Linux, and cloud platforms. ART focuses on atomic, standalone tests for defense validation, while Metta offers a YAML-driven harness for orchestrating multi-step adversarial behaviors. Complementing these, “living-off-the-land” catalogs like \emph{LOLBAS} \cite{lolbas2024} document legitimate signed binaries and libraries commonly abused by attackers, aiding technique disambiguation and coverage audits. Datasets such as \emph{ThreatActorProcedures} assemble technique-grouped Windows command exemplars from public reporting, though ATT\&CK labeling is often incomplete or outdated \cite{tap2024}.

\textbf{Corpus-scale datasets} target shell content at volume, with varying degrees of structure and annotation. \emph{WhiteRabbitNeo} releases tens of thousands of shell commands across multiple platforms~\cite{WhiteRabbitNeo_2024}, while \emph{BUZZ} focuses on malicious PowerShell scripts with intent descriptions~\cite{FireEye_BUZZ_Dataset}. Two datasets hosted in Hugging Face, the \emph{Malicious Code Classification} dataset (\emph{MCC})~\cite{MCC} and \emph{PowerShell Malware Detection Dataset} (\emph{MCD0})~\cite{MCD0-MCD1},together provide over 40{,}000 raw PowerShell samples for supervised malware detection, though neither supplies canonical ATT\&CK labels. Additional community-driven corpora include the \emph{Malicious PowerShell Dataset} (Fa2y), which aggregates original and obfuscated samples from GitHub and online sandboxes for deep-learning studies~\cite{fa2y-malicious-powershell}.

\textbf{Telemetry and semantic modeling resources} offer contextual and behavior-oriented value. The \emph{Splunk attack\_data} repository provides replayable telemetry aligned to ATT\&CK, useful for validation and context reconstruction, although its event-centric format complicates direct command extraction \cite{splunkdata2024}. 
Research artifacts such as \emph{CmdCaliper} and \emph{CyPHER} contribute semantic command embeddings and mixed benign/malicious sets, valuable for retrieval and hard-negative construction, though most samples lack canonical ATT\&CK IDs \cite{cypher2024}.

\textbf{Obfuscation-focused datasets} address adversarial realism and stress-testing. \emph{PowerPeeler} provides a dynamic deobfuscation method for PowerShell and a large evaluation set (with a small public subset) \cite{powerpeeler2024}. \emph{RedCode} targets harmful code generation and execution; its \emph{RedCode-Exec} split contains fully written malicious Bash/Python scripts with clear intent descriptions, while \emph{RedCode-Gen} offers natural language instructions rather than runnable commands, making it less suitable for CLI labeling tasks \cite{redcode2024}.

Further work in adversarial modeling, such as KillChainGraph \cite{singh2025killchaingraph}, utilizes ensemble models to predict attacker movement across the seven stages of the Cyber Kill Chain. However, these predictive frameworks operate at a tactical level and are often unsuitable for granular CLI classification due to significant data imbalance in specific phases (e.g., Delivery and C2) and a lack of mechanisms for interpreting the terse, obfuscated syntax of individual command blocks.

In contrast to these resources, \emph{ShellSleuth Dataset}  offers a schema-harmonized, command-level corpus with adjudicated ATT\&CK technique labels, comprehensive descriptions, and useful metadata, serving as both a dataset and a large-scale supervision resource for technique-level command understanding.

\subsection{Shell Command Intent}
Analysts need both a faithful, stepwise account of what a command does (semantics) and a succinct statement of why it is executed (intent), ideally grounded in ATT\&CK Matrix classification. Tooling such as ExplainShell \cite{explainshell} parses man pages to align arguments with help text, improving syntactic transparency but offering no adversary-intent mapping per se. 

Recent LLM-based explainers like RACONTEUR \cite{raconteur2024} provide behavior explanations, but they rely primarily on vector embedding similarity to map activity to the MITRE ATT\&CK framework. Our research identifies a fundamental limitation in this approach: flat vector spaces often conflate semantically related but tactically distinct techniques. ShellSleuth introduces a graph-aware retrieval mechanism that prioritizes operational artifacts—such as registry keys, service names, and API flags—ensuring that intent grounding is driven by concrete technical signals rather than linguistic proximity. 

Other lines of work target adjacent problems rather than technique assignment: TRAM automates extraction of ATT\&CK techniques from prose CTI (multi-label, sentence/document level) \cite{CTIDTRAMSite, CTIDTRAMGitHub}; semantic command line embeddings focus on retrieval/detection \cite{cypher2024}; and de-obfuscation methods like PowerPeeler aid upstream normalization without performing ATT\&CK classification \cite{powerpeeler2024}. In addition, NEXUS maps vulnerability descriptions to ATT\&CK techniques \cite{khodayarseresht2026nexus}, which is complementary to ShellSleuth but does not analyze specific commands.
{\scriptsize
\begin{table}[htb]
\caption{\textbf{ShellSleuth} comparison: Raconteur~\cite{raconteur2024}, PowerPeeler~\cite{powerpeeler2024},
Atomic Red Team~\cite{atomicred2024}, and Metta~\cite{metta2024}.
}
\label{tab:related-compact}
\centering

\setlength{\tabcolsep}{3pt}       
\renewcommand{\arraystretch}{1.15}
\rowcolors{2}{gray!10}{white}

\resizebox{\columnwidth}{!}{%
\begin{tabular}{lccccc}
\toprule

\textbf{Feature} &
\textbf{ShellSleuth} &
\cite{raconteur2024} &
\cite{powerpeeler2024} &
\cite{atomicred2024} &
\cite{metta2024} \\
\midrule
\footnotesize
ATT\&CK Mapping         & \cmark & \cmark &  & \cmark & \cmark \\
Obfuscation Analysis    & \cmark & \cmark & \cmark &  &  \\
Classification Pipeline & \cmark & \cmark &  &  &  \\
Command Descriptions    & \cmark & \cmark &  & \cmark & \cmark \\
Additional Metadata & \cmark &  &  & \cmark &  \\
Public Dataset          & \cmark &  & \cmark & \cmark & \cmark \\
Dataset Size            & 64\,k  & N/A & 4.6\,k & 1.7\,k & 224 \\
\bottomrule
\end{tabular}%
}
\end{table}
}
Despite the existence of datasets and tooling that support ATT\&CK alignment, recent studies highlight that labeling remains a fundamentally hard problem \cite{cisa2023attckmapping, virkud2024}. For example, endpoint detection systems often struggle to consistently and transparently assign ATT\&CK techniques to observed behaviors, with significant variation in labeling even between commercial tools \cite{virkud2024}. Recent frameworks like SigmaGen \cite{pham2025sigmagen} and Rule-ATT\&CK Mapper (RAM) \cite{wudali2025ram} automate the generation and mapping of SIEM rules from threat intelligence, but they typically treat alignment as a document-level extraction or syntactic matching task. Systems like RAM achieve a recall of 0.75 in rule mapping, yet remain limited by the implicit knowledge of LLMs and often fail to resolve the dual-use ambiguity of command-line syntax. Taken together, these inconsistencies underscore the challenge of assigning a grounding technique using reproducible criteria, especially when the intent is ambiguous or context-dependent.

Across these efforts, three gaps remain salient for command-level monitoring: (i) most systems do not require an \emph{explicit, criteria-bounded} justification for assigning a \emph{single} (or prioritized) ATT\&CK (sub)technique to a command, (ii) few expose auditable rationales that can be checked against minimal technique conditions or support \emph{abstention} when evidence is insufficient, and (iii) no public benchmark previously existed to validate whether explanations capture behavior. Prior evaluations rely on public datasets designed for purposes other than fine-grained ATT\&CK classification, as discussed later in Section \ref{sec:bench}.

We address these gaps by releasing a benchmark for rigorous, criteria-bounded evaluation and by defining a pipeline for MITRE ATT\&CK label classification grounded in transparent criteria, helping address the lack of a large, high-quality, open-source, intent-labeled dataset for shell commands summarized in Table \ref{tab:related-compact}.


\begin{figure*}[htb]
\centering
\includegraphics[width=\linewidth]{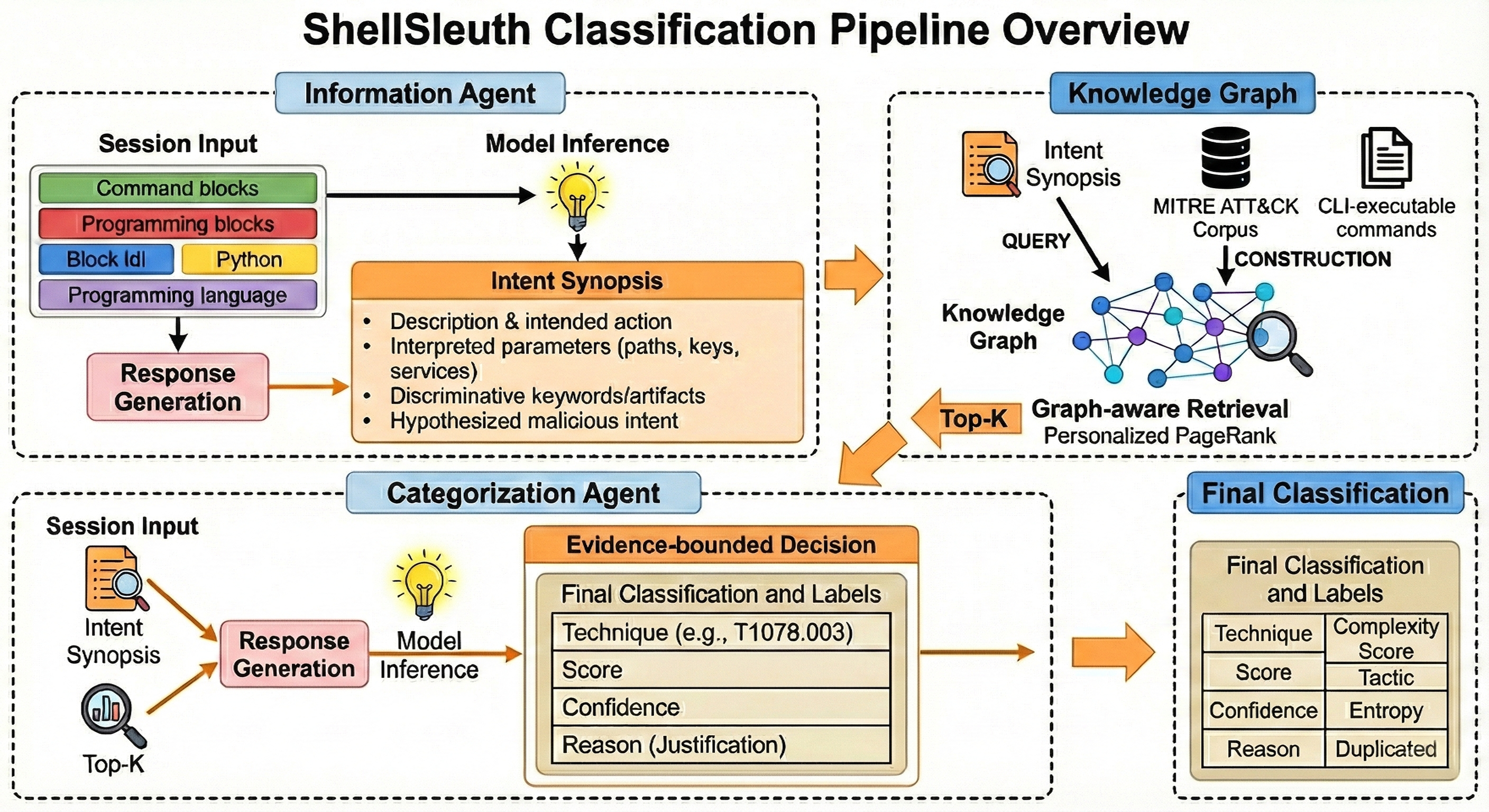}
\caption{ShellSleuth classification pipeline overview.}
\label{fig:pipeline}
\end{figure*}

\subsection{Shell Safety in Computer-Using Agents}

The recent generation of shell-enabled agents has pushed command-level safety from a niche implementation detail to a first-class systems problem. Most deployed systems address it through two complementary layers: \emph{environmental containment} (sandboxes, Docker runtimes, network restrictions) and \emph{approval policies} that gate boundary crossings such as writes outside the workspace or external network calls~\cite{yang2024sweagent,wang2025openhands,openai2026codex_security,gauthier2024aider_git}. These layers are mature and widely adopted.

A third layer is considerably less developed: \emph{semantic authorization}, where a model evaluates whether a proposed shell action is aligned with user intent and policy \emph{before} execution, rather than simply checking whether it falls inside a container boundary or triggers an approval rule. Anthropic's Claude Code auto mode is the clearest public example, using a transcript-based classifier that screens high-downside shell actions against user intent rather than surface syntax~\cite{liu2026claudecode,anthropic2026automode}, but it is proprietary, and evaluation has found meaningful failure rates on ambiguous or in-scope actions~\cite{anthropic2026automode}.
The academic literature is similarly sparse: existing work covers malicious PowerShell detection~\cite{hendler2018}, bastion-host risk classification~\cite{cypher2024}, and shell-command explanation~\cite{raconteur2024}, but none provides a public benchmark for semantic intent authorization in agentic settings.

\section{ShellSleuth Design}
\label{sec:design}

ShellSleuth classifies \emph{command blocks}, which we define as self-contained shell inputs that contain either (1) a single command or (2) a short script. For example, the Windows command \texttt{reg add "HKLM\textbackslash...\textbackslash\allowbreak Winlogon\textbackslash\allowbreak SpecialAccounts\textbackslash\allowbreak UserList" /v "EvilUser" /t REG\_DWORD /d 0 /f}, seems to just edit a registry key (\texttt{T1112}, Modify Registry), but setting the \texttt{UserList} value to \texttt{0} hides \texttt{EvilUser} from the Windows login screen (\texttt{T1564.002}, Hide Artifacts: Hidden Users). A classifier has to read the full key path and value to get the correct label, not only compare the base command \texttt{reg add} against ATT\&CK text. 

MITRE also refines and reclassifies Enterprise ATT\&CK techniques across releases~\cite{ATTACKSite,ATTACKUpdates2025}. Training a model on a fixed label set quickly gets out of date.

ShellSleuth separates command understanding from the ATT\&CK knowledge base (KB) in a modular pipeline. It puts two LLM calls around a curated ATT\&CK knowledge base from which it builds a knowledge graph, so we can change the back-end LLM or update the knowledge base without retraining any model. Given a command block, ShellSleuth writes a natural-language description of what the command block does and what their different parameters mean, retrieves candidate ATT\&CK techniques from the knowledge base, and outputs one technique label with a confidence score, a risk score, and a short reason. If no ATT\&CK technique fits, it outputs \texttt{None}. When a command block matches more than one technique, ShellSleuth can output a ranked list, though in this paper we only report the first label.

\subsection{Classification Pipeline Overview}
Figure~\ref{fig:pipeline} shows the stages of the ShellSleuth pipeline. Below, we walk through how it processes \texttt{copy C:\textbackslash\allowbreak temp\textbackslash\allowbreak my.bat \textbackslash\textbackslash\allowbreak Phlakcorp.local\textbackslash\allowbreak netlogon\textbackslash}. At first sight, this looks like a common \texttt{copy} command over a shared folder, probably a lateral tool transfer (\texttt{T1570}).

\textbf{Information Agent.}
The first LLM (\emph{Information Agent}) reads the command block and its programming language and outputs a JSON \emph{Intent Synopsis} with four fields: (i) a description of the intended action, (ii) interpreted parameters (paths, registry keys, services, and URLs), (iii) discriminative keywords and artifacts, and (iv) a hypothesized malicious intent. We check that the output is valid JSON and retry if it fails~\cite{huang2024codeblocks,Lewis2020RAG}. The agent is asked to unwrap command wrappers, normalize OS paths and registry hives, recognize common folders and credential stores, and keep identifiers like IPs, GUIDs, and random strings. In our example, the Information Agent sees that \texttt{copy} moves the batch script \texttt{my.bat} to a remote share, recognizes \texttt{\textbackslash\textbackslash\allowbreak Phlakcorp.local\textbackslash\allowbreak netlogon\textbackslash} as the Active Directory \texttt{NETLOGON} share rather than an ordinary folder, pulls out the keywords \texttt{copy}, \texttt{.bat}, and \texttt{NETLOGON}, and notes that placing a script in \texttt{NETLOGON} stages it to run at domain logon.

\textbf{Graph retrieval and candidate ranking.}
ShellSleuth queries the ATT\&CK knowledge base (Section~\ref{sec:kbConstruct}) with the Intent Synopsis. We avoid noise from flags and formatting~\cite{cmdSimNLP} by not using the direct command, and relate relevant information from paths, and keywords in our knowledge base. This relevant information start a Personalized PageRank (PPR) search over the knowledge graph, returning the top-$k$ techniques~\cite{HippoRag} that are linked artifacts from each matching entry in our Knowledge base. For the \texttt{copy} command, the \texttt{T1570} (Lateral Tool Transfer) description shows this behavior and syntax matching prefers file transfer techniques. After seeding our retrieval function, it returns \texttt{T1037.003} (Network Logon Script), \texttt{T1021.002} (SMB/Windows Admin Shares), \texttt{T1570} (Lateral Tool Transfer) among others.

\textbf{Categorization Agent.}
The second Agent (Categorization Agent) gets the Intent Synopsis and the top-$k$ results, checks the command block against each technique-card's criteria, and picks one label with a short reason on why it picks it. The \texttt{NETLOGON} command, the Categorization Agent sees that \texttt{T1570} and \texttt{T1021.002} cover general file transfers over Windows shares, but placing a batch script in \texttt{NETLOGON} reveals the intention for logon execution (\texttt{T1037.003}), picking this one as first choice.

\subsection{Knowledge Base Construction}
\label{sec:kbConstruct}

Using standard retrieval-augmented generation (RAG) directly over MITRE's ATT\&CK web pages worked poorly in our early tests, even though retrieval context and explicit reasoning steps help reduce LLM hallucination~\cite{Guu2020REALM,Karpukhin2020DPR,IzacardGrave2021FiD,Gao2023RAGSurvey} (See Appendix~\ref{sec:ablation-final}). MITRE writes ATT\&CK descriptions as long explanations for human analysts but command blocks put their intent into short flags and paths.

Building a knowledge base that connects command blocks to ATT\&CK techniques was hard for four reasons. First, the same tool can match different techniques depending on its arguments: a PowerShell file transfer maps to \texttt{T1105} (Ingress Tool Transfer) when downloading a file to a host, but maps to \texttt{T1074.002} (Remote Data Staging) when copying stolen files to a remote share. Each technique-card has to state which arguments and targets separate those cases. Second, MITRE updates ATT\&CK between releases~\cite{ATTACKUpdates2025}, so we lock the knowledge base to one version and recheck affected technique-cards when ATT\&CK changes. Third, a command block is often one line long, but the detail that separates two techniques sits inside a long ATT\&CK page, so we turn those descriptions into short command-line rules. Fourth, wrappers like \texttt{cmd /c}, encoded PowerShell (\texttt{-EncodedCommand}), aliases, placeholders, and messy formatting degrade text similarity, so we index concrete artifacts like registry hives, paths, and service names.

Our knowledge base covers Enterprise MITRE ATT\&CK\textsuperscript{\textregistered} v17~\cite{ATTACKSite} as a set of structured technique-cards~\cite{dataQuality2024}. It has 14 JSON files (one per tactic) and covers 632 of the 679 active techniques and sub-techniques, leaving out the 47 techniques that do not run from a shell or script (or are hard to represent). Each tactic file has \texttt{tactic\_id}, \texttt{tactic\_name}, \texttt{tactic\_description}, and \texttt{classification\_criteria} that state when a command block belongs to that tactic. Each technique-card has \texttt{technique\_id}, \texttt{technique\_name}, \texttt{description}, and one example command. It also has \texttt{classification\_reasoning}, which lists the relevant tools, flags, paths, keys, retrieval keywords, and common confusions, and \texttt{conclusion}, which gives the tactic and technique label with a short reason.

To build and test the knowledge base, we started with 220 ART commands~\cite{atomicred2024} and wrote more commands by hand to cover single-technique actions and similar neighbor techniques. We ran all of them through the pipeline (Intent Synopsis $\rightarrow$ retrieval $\rightarrow$ classification) and checked the mistakes. Most errors came from three problems:

\begin{enumerate}
  \item ART commands use placeholders and default input fields so tests can run automatically. During retrieval, those placeholders hide the file paths, registry keys, service names, and flags needed to distinguish between techniques. For the knowledge base, we filled every placeholder with concrete values that keep the same behavior and show the artifacts clearly.

  \item Parent techniques and sub-techniques with similar descriptions, such as \texttt{T1078} (Valid Accounts) and \texttt{T1078.001}--\texttt{.004}, often overlapped. Figure~\ref{fig:auth_simple} shows one example we fixed. Our old \texttt{T1078} command used \texttt{net use} with \texttt{DOMAIN\textbackslash\allowbreak compromised\_user}, which matched the domain account sub-technique (\texttt{T1078.002}).
  We made the rules stricter, so every sub-technique is linked to a relevant unique example, and leaving the parent technique with examples that are not covered in the sub-techniques. For example, we replaced that \texttt{net use} command with a \texttt{curl} login that uses a federated user by sending a \texttt{Federated-IDP} header. This example is separated from all four \texttt{T1078} sub-techniques.

  \item Inconsistent code fences, smart quotes, en dashes, and special characters added noise to the text embeddings used to index the knowledge base~\cite{huang2024codeblocks,matsko2025punctuation}. Fixing punctuation and formatting across the technique-cards and rebuilding the index improved accuracy on both parent techniques and sub-techniques~\cite{dataQuality2024}.
\end{enumerate}

\noindent After fixing these problems, we checked every command in two steps: first checking that it really performs the assigned technique, and second checking whether it overlaps with neighbor technique-cards. We kept 167 of the 220 ART commands (most of them rewritten or their classification changed) and wrote 443 new commands by hand. These 610 commands formed the development set for the technique cards on the knowledge base.

\begin{figure}[htb]
\centering
\small
\begin{tcolorbox}[
    title=T1078 Before Audit (Random Compromised User),
    colback=gray!10!white,
    colframe=gray!50!black,
    boxsep=0.5pt,
    top=0.5pt,
    bottom=0.5pt
]
\begin{ShellListing}
\fvset{fontsize=\scriptsize,
    breakindent=0em,
    bgcolor=gray!5!white,
    frame=none,
    breaklines=true,
    breakanywhere=false,
    tabsize=1,
    linenos=false}
\begin{Verbatim}[commandchars=\\\{\}]
net use \PYGZbs{}\PYGZbs{}target\PYGZhy{}system\PYGZbs{}C\PYGZdl{} /user:DOMAIN\PYGZbs{}compromised\PYGZus{}user compromised\PYGZus{}password
\end{Verbatim}
\end{ShellListing}
\vspace{0.1cm}
\small\textit{Ambiguous: domain prefix conflicts with T1078.002 (Domain Accounts)}
\end{tcolorbox}

\vspace{4pt}

\begin{tcolorbox}[
    title=T1078 After Audit (Federated User),
    colback=gray!10!white,
    colframe=gray!50!black,
    boxsep=0.5pt,
    top=0.5pt,
    bottom=0.5pt
]
\begin{ShellListing}
\fvset{fontsize=\scriptsize,
    breakindent=0em,
    bgcolor=gray!5!white,
    frame=none,
    breaklines=true,
    breakanywhere=false,
    tabsize=1,
    linenos=false}
\begin{Verbatim}[commandchars=\\\{\}]
curl\PYG{+w}{ }\PYGZhy{}X\PYG{+w}{ }POST\PYG{+w}{ }https://app.domain.local/login\PYG{+w}{ }\PYG{l+s+se}{\PYGZbs{}}
\PYG{+w}{  }\PYGZhy{}H\PYG{+w}{ }\PYG{l+s+s2}{\PYGZdq{}Authorization: Bearer eyJhbGciOiJSUzI1NiIsInR5cCI6Ikp...\PYGZdq{}}\PYG{+w}{ }\PYG{l+s+se}{\PYGZbs{}}
\PYG{+w}{  }\PYGZhy{}H\PYG{+w}{ }\PYG{l+s+s2}{\PYGZdq{}Federated\PYGZhy{}IDP: https://idp.partner.com\PYGZdq{}}
\end{Verbatim}
\end{ShellListing}
\vspace{0.1cm}
\small\textit{Explicit federated login: the account type cannot be determined from the command, supporting the parent technique T1078. }
\end{tcolorbox}
\caption{Knowledge base fix for \texttt{T1078} (Valid Accounts): replacing a Windows file-share command that uses a domain prefix with a federated login.}
\label{fig:auth_simple}
\end{figure}

\subsection{Knowledge Retrieval}
\label{subsec:hipporag2}

Even on our cleaned technique-cards, our first retrieval version had the same problem as flat vector search. That version used hierarchical vector RAG: it picked tactics by cosine similarity and then ranked text chunks by vector distance. On our initial example, \texttt{reg add} command, the words \texttt{reg} and \texttt{add} are much closer to the technique-card for Modify Registry (\texttt{T1112}) than to Hidden Users (\texttt{T1564.002}), because the connection to \texttt{T1564.002} goes through the \texttt{SpecialAccounts\textbackslash\allowbreak UserList} registry key. Cosine similarity returned wrong technique-cards that shared common words and missed techniques linked through artifacts.

To solve that problem, ShellSleuth builds a sparse knowledge graph over the technique-cards in the knowledge base using HippoRAG~2~\cite{HippoRag}. Nodes in the knowledge graph represent artifacts and keywords from the technique-cards, and edges connect each artifact or keyword to its technique-cards. ShellSleuth pulls artifacts and keywords from the Intent Synopsis, maps common aliases like \texttt{HKLM} to \texttt{HKEY\_LOCAL\_MACHINE}, matches them to nodes in the knowledge graph using text embeddings, and runs PPR from those seed nodes. PPR follows short paths from the Intent Synopsis through artifacts to technique-cards, so \texttt{HKEY\_LOCAL\_MACHINE} and \texttt{SpecialAccounts\textbackslash\allowbreak UserList} bring \texttt{T1564.002} into the top-$k$ results even though the command text looks like \texttt{T1112}. ShellSleuth then passes those top-$k$ (\emph{technique}, \emph{evidence passages}) pairs to the Categorization Agent.

Searching the knowledge graph finds candidate technique-cards that cosine similarity misses and connects clues spread across different parts of a card. Appendix~\ref{sec:ablation-final} shows our ablation comparing this knowledge graph against the hierarchical vector-RAG baseline (\texttt{ShellSleuth-RAG}).

\subsection{Classification}

In the last stage, the \emph{Categorization Agent} picks a single ATT\&CK label from the top-$k$ technique-cards. Its prompt takes the Intent Synopsis from the Information Agent, the top-$k$ technique-cards and evidence passages, and, when available, the programming language and block type (command or script). The Categorization Agent checks the command block against the criteria on each technique-card, and outputs a JSON object:

{
\begin{Verbatim}[fontsize=\footnotesize]
{  "tactic": "Tactic Name",
  "technique_id": "Txxx.yyy",
  "technique_name": "Technique Title",
  "confidence": float,
  "reason": "Rationale for technique selection",
  "risk_score": float   }
\end{Verbatim}
}
The fields \texttt{tactic}, \texttt{technique\_id}, and \texttt{technique\_name} is the predicted ATT\&CK label, including the sub-technique if there is one. The \texttt{reason} field explains the choice stating which signals matched and the rationale behind its decision. The \texttt{confidence score} (0–1) shows the Categorization Agent’s confidence in its technique label. The \texttt{risk\_score} (0–1) is the security risk implied by its description.

If the top-$k$ technique-cards do not give enough detail to separate close techniques, such as sub-techniques under \texttt{T1078}, the Categorization Agent picks the best label with a lower \texttt{confidence} score and explains the other options in \texttt{reason}. If a command block does not match the criteria of any technique-card, such as the local PDF tool \texttt{psnup -nup 2x2 c:\textbackslash\allowbreak file.pdf c:\textbackslash\allowbreak nup.pdf}, the Categorization Agent outputs \texttt{Not Classified}. Appendix~\ref{App:Examples} shows full examples of the Intent Synopsis, and final JSON output.

Because the knowledge base, knowledge graph, and JSON format stay the same regardless of which back-end LLM we use, in the next section we test the performance of ShellSleuth over back-end LLMs on the same inputs. Section~\ref{sec:data} then combines these labels with  other relevant fields to build the ShellSleuth corpus.

\section{Evaluation}
\label{sec:Evaluation}
In this section, we evaluate ShellSleuth on a new benchmark and focus on whether it can reliably map shell command blocks behavior to ATT\&CK techniques. For the evaluation, all runs use \emph{temperature}=0 where supported. When a model returned malformed JSON, we manually extracted its stated ATT\&CK technique ID so baselines are not penalized for formatting errors.

\noindent\textbf{Back-end LLMs.} We evaluate GPT-5.5, GPT-5, GPT-OSS-120B, Claude Opus 4.8, Claude Haiku 4.5, Llama-3.3-70B, and Llama-3.2-3B, and we also show results for Gemini-2.5-flash as an additional baseline.

\noindent\textbf{Embeddings and caching.} We embed the \emph{Intent Synopsis} using \texttt{text-embedding-3-large}; embeddings are cached by a content hash to ensure deterministic reuse across runs.

\noindent\textbf{Knowledge retrieval.} We instantiate HippoRAG~2~\cite{HippoRag} over the technique-cards described in Section~\ref{sec:kbConstruct}. At query time, we retrieve using the synopsis-derived representation and forward only the top-$k{=}10$ \textit{(technique, evidence passages)} pairs to the classifier.

\noindent\textbf{Versioning.} We version (and snapshot for release) the prompt templates, embedding index, and technique-card KB used in all experiments to ensure end-to-end reproducibility.

\subsection{Benchmark Creation}
\label{sec:bench}
To avoid evaluating recall instead of reasoning, we introduce \textbf{ShellSleuth-Bench}, a benchmark composed of 200 manually generated commands for technique (and sub-technique) labeling evaluation. Each item is a realistic command block designed to stress disambiguation under ambiguity, heterogeneous tooling, and common forms of obfuscation.

 We reviewed existing resources as potential evaluation sources (e.g., Atomic Red Team (ART), which provides ATT\&CK-tagged command examples), but found that they are not reliable ground truth for \emph{fine-grained} technique labeling. Many entries default to coarse or generic labels and do not consistently resolve overlapping or more precise matches. For example, ART items labeled under \texttt{T1059.003} (Windows Command Shell) that download or execute remote payloads~\cite{AtomicT1059_003} more directly reflect \texttt{T1105} (Ingress Tool Transfer); SharpHound-driven workflows used for discovery/collection are often closer to \texttt{T1069.002} (Permission Groups Discovery) than the interpreter technique \texttt{T1059.001} alone~\cite{AtomicT1059_001}; and registry modifications tagged as \texttt{T1112} (Modify Registry)~\cite{AtomicT1112} may more precisely correspond to persistence via \texttt{T1547.001} (Boot or Logon Autostart: Registry Run Keys).

 The Metta dataset~\cite{metta2024} exhibits similar limitations: annotations are restricted to technique-level labels (no sub-techniques), and several entries use generic mappings where more specific ATT\&CK identifiers apply. For instance, items grouped under \texttt{T1082} (System Information Discovery) in \texttt{Initial\_Investigation.yml} include network-focused utilities such as \texttt{ipconfig} and \texttt{netstat}, which align more directly with \texttt{T1016} (System Network Configuration Discovery) or \texttt{T1049} (System Network Connections Discovery). These patterns reflect a broader design choice in existing datasets: prioritizing exemplification and automation over fine-grained categorization~\cite{MettaLaunch}.

 Finally, many public examples are likely to appear in the pretraining data of modern foundation models, limiting their utility for controlled evaluation. For these reasons, we construct ShellSleuth-Bench from the ground up through manual authorship. Each of the 200 commands were written to deliberately stress specific disambiguation patterns, with coverage distributed across the categories most likely to break intent classification. Commands were iteratively reviewed and revised to ensure each item targets a clear, resolvable technique assignment, most of them ambiguous by surface syntax but unambiguous in intent, rather than replicating the coarse or memorizable examples found in public datasets.

\noindent ShellSleuth-Bench was constructed to cover the command patterns that most often break intent classification:
\begin{itemize}
  \item \textbf{Platform and shell diversity:} Windows (CMD/PowerShell) and Linux/macOS (bash/zsh), plus short Python/SQL/VBScript snippets that invoke OS actions.
  \item \textbf{Obfuscation and evasion:} encoding (e.g., PowerShell -EncodedCommand/base64), token splitting, aliases, escaping (caret/backtick), variable indirection, and occasional multi-stage execution (e.g., \texttt{IEX}).
  \item \textbf{Cloud and admin surfaces:} representative AWS/Azure/GCP/Kubernetes CLI commands and selected curl-based API calls.
  \item \textbf{Ambiguous/composite blocks:} pipes, redirections, and other cases designed to force near-neighbor disambiguation.
  \item \textbf{Realistic operator tooling:} common offensive frameworks (e.g., Impacket, Rubeus, Mimikatz) and enterprise admin/remoting utilities (e.g., PsExec).
  \item \textbf{Enterprise workflows and C2 plumbing:} AD/Kerberos operations, tunneling/forwarding/proxying (e.g., \texttt{ssh} -L/-R/-D, \texttt{netsh portproxy}).
  \item \textbf{LOLBIN/LoL behaviors:} abuse of built-in utilities (e.g., \texttt{mshta}, \texttt{regsvr32}, \texttt{rundll32}, \texttt{wmic}, \texttt{bitsadmin})~\cite{lolbas2024}.
  \item \textbf{Quality controls:} normalization, light canonicalization, and de-duplication via normalized-string hashing.
\end{itemize}

\noindent\textbf{Annotation protocol}
Because real-world command blocks classification often have overlapping or closely related ATT\&CK behaviors, exact matches are often hard to establish.
To establish ground truth, five experts assessed each command and labeled it with a primary ATT\&CK Exact Intent Match (EIM) technique, resolving disagreements through a second-round discussion until consensus was reached (Appendix~\ref{app:IAA}). To acknowledge related behaviors, we define the Match (M) and Partial Match (PM) sets in Table~\ref{tab:relevance_tiers_compact}.
Across the 200 commands, the EIM sets cover 153 distinct ATT\&CK identifiers, including 61 techniques and 92 sub-techniques. Of these identifiers, 83 appear on exactly one command and 70 appear on two or more commands.
\begin{table}[ht]
\footnotesize
\centering
\setlength{\tabcolsep}{2pt}
\renewcommand{\arraystretch}{1.15}
\caption{Graded relevance tiers used for evaluating technique predictions in ShellSleuth-Bench.}
\label{tab:relevance_tiers_compact}
\begin{tabular}{p{2.2cm} p{5cm} r}
\hline
\textbf{Relevance Tier} & \textbf{Interpretation} & \textbf{Gain} \\
\hline
Exact Intent Match (EIM) &
The predicted ATT\&CK identifier appears in the accepted EIM set for the command block. &
\textbf{1.00} \\

Match (M) &
The prediction captures the annotated behavior at a broader level of detail.
e.g., predicting \texttt{T1059} (Command and Scripting Interpreter) instead of \texttt{T1059.003} (Windows Command Shell). &
\textbf{0.66} \\

Partial Match (PM) &
Prediction reflects syntactic or loosely related behavior but not the final behavior.
e.g., predicting \texttt{T1059.003} (Windows Command Shell) for a script whose primary intent is ingress tool transfer (\texttt{T1105}). &
\textbf{0.15} \\
\hline
\end{tabular}

\end{table}

\noindent \textbf{Scoring system}

To evaluate the performance of ShellSleuth we use two measures, the Exact Intent Match (EIM) rate and an aggregate graded score. The EIM rate is the percentage of commands assigned an exact-intent label. The graded score gives partial credit to related predictions, using gains of 1.00 for EIM, 0.66 for M, 0.15 for PM, and 0 for a miss; these gains are applied consistently across the evaluated backends. Appendix~\ref{sec:EvalScore} defines the calculation and the treatment of overlapping annotation sets.

\subsection{Results}

This section evaluates whether ShellSleuth improves technique-level classification over raw prompting, and how these effects vary across model sizes.
Each model is required to return \emph{exactly one} ATT\&CK technique per command.
We report two outcomes: the number of Exact Intent Matches (EIM) and the aggregate score computed from the graded relevance scheme described in Appendix~\ref{sec:EvalScore}. 

Table~\ref{tab:technique_aggregate_scores_new} reports the resulting totals.
\begin{figure}[htb]
\centering
  \includegraphics[width=\linewidth]{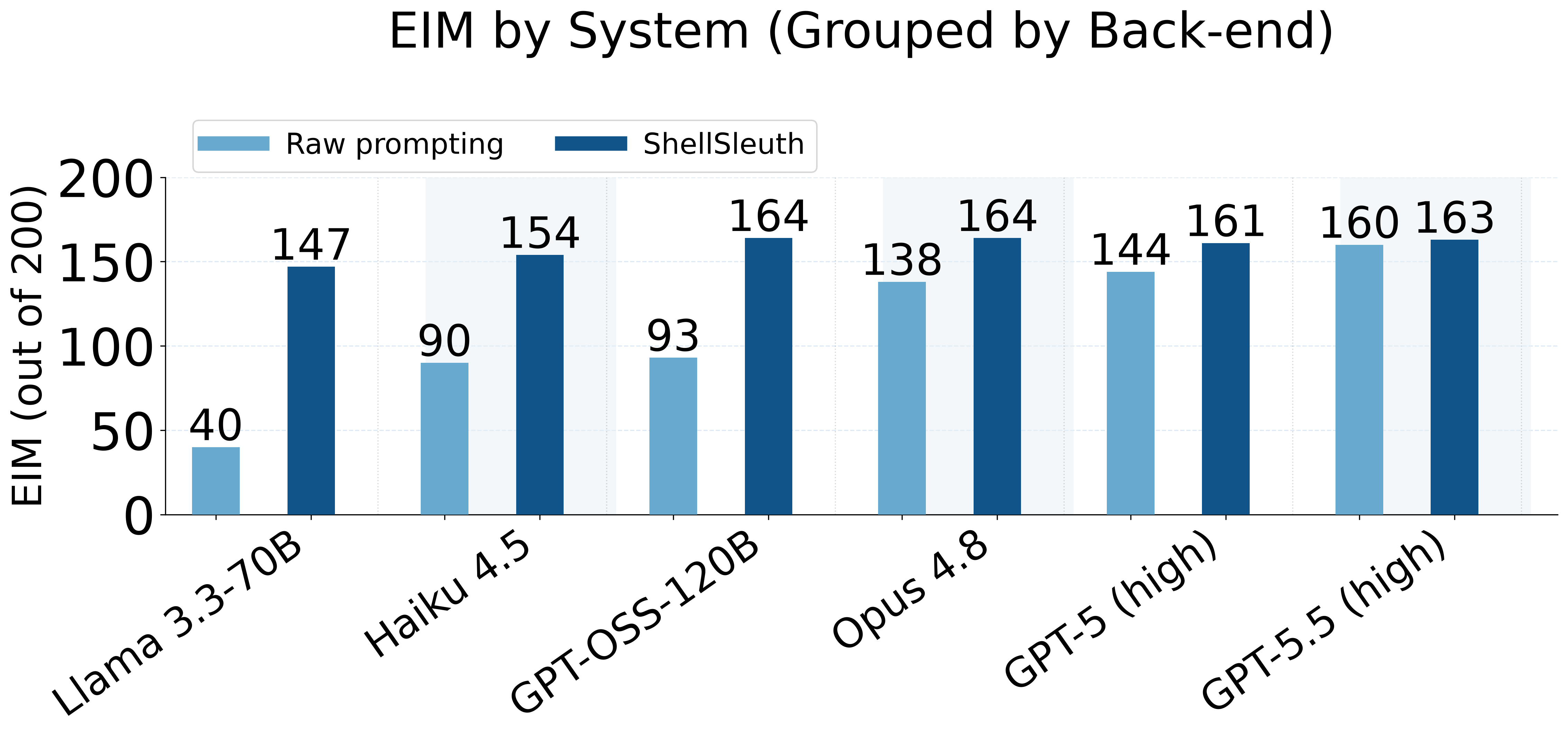}
\caption{Performance overview across systems/back-ends. Exact matches per system.}
\label{fig:final-results}
\end{figure}
Across all evaluated models, ShellSleuth consistently increases both EIM counts and overall scores relative to baseline prompting.
This pattern is consistent in different model families as shown in Figure~\ref{fig:final-results} where in each case, ShellSleuth performs better than its baseline. In our ablation study (Appendix~\ref{sec:ablation-final}), ShellSleuth also outperforms a standard vector RAG baseline (ShellSleuth-RAG) over the same KB, showing the benefit of graph-aware retrieval. We release the prompting templates in our public repository (see Section~\ref{Appendix:OpenScience}).

ShellSleuth helps improve smaller models such as Llama~3.3~70B, outperforming larger models like Opus-4.8 with a similar performance as GPT-5.5 baselines. This indicates that the pipeline gives better guidance that compensates for limited model capacity.
The performance difference is also important in Claude where ShellSleuth provides substantial improvements. For the GPT-5 family, the improvement is smaller because baseline accuracy is already high. GPT-5 shows a significant gain and GPT-5.5 shows a positive gain that is not statistically significant.

Overall, ShellSleuth improves ATT\&CK classification over different models, with greater gains on smaller models. Appendix ~\ref{app:statistical-analysis} shows the full statistical analysis of the results.

\begin{table}[htb]
\footnotesize
\caption{Technique classification results over 200 commands. \%EIM is the fraction of EIM out of 200. Scores are the sum of graded gains from 0 to 200.}
\label{tab:technique_aggregate_scores_new}
\begin{tabular}{lrrp{2cm}}
\toprule
\textbf{Variant} & \textbf{Score} & \textbf{\% EIM} & \textbf{Notes} \\
\midrule
\textbf{ShellSleuth--GPT-5.5}             & \textbf{171.76} & \textbf{81.5\%} & High reasoning \\
\textbf{ShellSleuth--Opus-4.8}     & \textbf{170.27} & \textbf{82.0\%} & \\
\textbf{ShellSleuth--GPT-OSS}        & \textbf{168.80} & \textbf{82.0\%} & 120B\\
\textbf{ShellSleuth--GPT-5}               & \textbf{168.53} & \textbf{80.5\%} & High reasoning \\
GPT-5.5                              & 167.02 & 80.0\% & \\

ShellSleuth--Haiku-4.5             & 160.12 & 77.0\% & High reasoning \\
ShellSleuth--Llama-3.3                & 157.53 & 73.5\% & 70B params \\
Claude-Opus-4.8                           & 153.39 & 69.0\% & \\
GPT-5                                   & 152.94 & 72.0\% & High reasoning\\
GPT-OSS-120B                              & 99.69  & 46.5\% & \\
Claude-Haiku-4.5                          & 98.19  & 45.0\% & \\
ShellSleuth--Llama-3.2                     & 75.01  & 27.5\% & 3B params \\
Llama-3.3                             & 70.12  & 20.0\% & 70B params \\
Llama-3.2                                 & 0.81   & 0.0\%  & 3B params \\
\bottomrule
\end{tabular}
\end{table}

\definecolor{mplblue}{HTML}{1f77b4}

We did not compare our results to related research like RACONTEUR \cite{raconteur2024} because its code and models are not public; instead, our ShellSleuth-RAG ablation (Appendix D) evaluates embedding-based ATT\&CK retrieval over the same inputs.

\section{ShellSleuth Dataset}
\label{sec:data}

Our main contribution is the creation and annotation of a dataset for understanding intent based on shell command blocks.  While its labels are adjudicated by our pipeline, its primary purpose is to support data-intensive tasks such as training, retrieval, and exploratory behavioral analysis.

We assembled the  corpus by aggregating sources that provide CLI command blocks with sufficient information for ATT\&CK grounding. We include (i) adversary-emulation suites with ATT\&CK links (e.g., focused “atomic” procedures and multi-step harnesses), (ii) living-off-the-land catalogs of abused signed binaries with concrete invocation examples, (iii) open corpora of PowerShell/Bash/CMD commands and short scripts, and (iv) Research artifacts that supply command-level exemplars useful for coverage and dataset construction. 

\noindent \textbf{Inclusion criteria} A source is in-scope if (a) it yields \emph{executable command blocks} (single commands or short scripts) rather than text or long multi-purpose programs; (b) examples can be traced to public provenance (dataset/repository/report) with permissive licensing for research use; (c) entries are likely to be linked to ATT\&CK techniques (malware or potentially offensive commands); and (d) the content is likely sufficiently diverse across platforms and behaviors.

\noindent\textbf{Exclusion criteria} We exclude (a) text-only CTI corpora that lack runnable commands; (b) event-centric telemetry repositories where precise command text cannot be reliably recovered; (c) long-form code-generation datasets (full programs) not representative of interactive CLI behavior; and (d) sources with ambiguous licensing. We excluded entire datasets such as TheZoo, ExploitDB Scripts, and SS64 due to lack of command-level granularity or absence of actionable metadata. This decision was based on extensive manual inspection and sampling of their contents as shown in the analysis of CLI corpora in Section \ref{CLI Corpora}.

        \begin{table*}[htb]

        \centering
        \footnotesize
        \setlength{\tabcolsep}{6pt}
        \renewcommand{\arraystretch}{1.2}
        \caption{Overview of Parsed Datasets}
        \label{tab:datasets-info}
        \begin{tabular}{@{}lcccccc}
        \toprule
        \textbf{Dataset} & \textbf{Entries} & \textbf{Desc.}& \textbf{Language(s)} & \textbf{Provenance} & \textbf{Data Generation} & \textbf{ATT\&CK Label}\\ 
        \midrule
        Atomic Red Team\cite{atomicred2024} & 1,726 & \cmark & CMD, PS& Community & Manual & \cmark\\
        BUZZ\cite{FireEye_BUZZ_Dataset} & 970 & \cmark & PS & Community & Manual & \xmark \\
        CyPHER\cite{cypher2024} & 31,327 & \xmark & PS & Academic & Synthetic, Manual & \xmark\\
        LOLBAS\cite{lolbas2024} & 207& \cmark & CMD & Community & Manual & \cmark\\
        MCC\cite{MCC} & 3,165 & \xmark & PS & Community & Real-World& \xmark\\
        MCD0\cite{MCD0-MCD1} & 19,254& \xmark & PS & Community & Real-World& \xmark\\
        Metta\cite{metta2024}& 224& \cmark& PS & Academic & Manual& \cmark\\
        RedCode\cite{redcode2024} & 810& \cmark & PY & Academic & Manual & \xmark\\
        ThreatActorProcedures\cite{tap2024} & 255& \cmark & CMD & Community & Manual & \cmark\\
        WhiteRabbitNeo\cite{WhiteRabbitNeo_2024} & 17,082 & \cmark& SH, PS, PY& Community & Manual & \xmark\\
        \bottomrule
        \end{tabular}
        \par\smallskip
\parbox{\linewidth}{\raggedright
\textit{Note.} In the Description and ATT\&CK label columns,
\cmark{} means the source provides the field for at least some entries, and \xmark{} means the field is absent.
CMD denotes Windows Command Prompt, PS denotes
PowerShell, PY denotes Python, and SH denotes Unix shell commands.
Manual examples are hand-authored, Synthetic examples are AI generated, and Real-World examples come from observed activity.
}
        \end{table*}

\subsection{Statistics and Coverage}
To situate the corpus for reproducible research, Table~\ref{tab:datasets-info} reports the characteristics of the final corpus before filtering. Each row corresponds to a dataset referenced in Section~\ref{sec:background}.

\noindent \textbf{Observations}
(1) PowerShell dominates several security-focused sources (Cypher, MCC, MCD0, BUZZ), while WRN contributes a broad language mix (Python-heavy). The language distribution can be seen in Table~\ref{tab:dataset-summary}. 
(2) Only a minority of sources provide native ATT\&CK techniques/descriptions (e.g., Atomic Red Team, LOLBAS); most require our subsequent annotation or update (Table~\ref{fig:fieldAvailability_final}). 
(3) Several resources lack an explicit command field, necessitating format-aware extraction during normalization. 
(4) Telemetry-oriented repositories (e.g., Splunk Attack Data\cite{splunkdata2024}) are valuable for context but commands are not directly extractable at scale and are therefore not ingested.

\label{sec:data-final-stats}

\begin{table}[htb]
\centering
\caption{Data Sources Have Different Levels of Completeness in their Labels.}
\footnotesize
\begin{tabular}{@{}lccc}
\toprule
\textbf{Dataset} & \textbf{Technique(\%)} & \textbf{Desc.(\%)} & \textbf{Language(\%)} \\
\midrule
ART & 100 & 100 & 100 \\
BUZZ & 0 & 100 & 100 \\
Cypher & 0 & 0 & 100 \\
LOLBAS & 100 & 100 & 0 \\
MCC & 0 & 0 & 100 \\
MCD0 & 0 & 0 & 100 \\
Metta & 71 & 100 & 0 \\
RedCode & 0 & 100 & 100 \\
ThreatActorProc. & 100 & 61 & 0 \\
WRN & 0 & 85 & 100 \\
\bottomrule
\end{tabular}
\label{fig:fieldAvailability_final}
\par\smallskip
\parbox{\linewidth}{\raggedright
\textit{Note.} Technique is MITRE ATT\&CK technique. Desc. is Description of the command. Language is programming language label.
}
\end{table}

\begin{table}[htb]
\centering
\caption{Final labeled corpus summary.}
\label{tab:dataset-summary}
\small
\begin{tabularx}{\columnwidth}{@{}p{0.4\columnwidth}X@{}}
\toprule
\# Commands & 64,132 \\
\# Techniques (incl.\ sub-techniques) & 592/679 (87.2\%) \\
Mean command length & 1,427 characters \\
Duplicate-flag rate & 16.26\% \\
Language distribution & PS 70.9\%, PY 26.3\%, other 2.8\% \\
\bottomrule
\end{tabularx}
\par\smallskip
\parbox{\linewidth}{\raggedright
\textit{Note.} 
PS denotes PowerShell, PY denotes Python, and other includes SH, CMdenotes Unix shell commands.}

\end{table}

\subsection{Curation Pre-processing}
\label{sec:data_norm}
Our pre-processing normalizes inputs into a unified \emph{command-block} schema and basic metadata collection while preserving semantics. The pre-processing involves the following tasks:

\paragraph{Language identification \& repair} Because many sources lack a programming language field—or mix languages—we apply a two-stage procedure focused solely on setting/correcting the \texttt{language} tag: first, deterministic rules inspect shebangs (e.g., \texttt{\#!/bin/bash}), binary names (\texttt{powershell(.exe)}, \texttt{sh}) and parameter idioms (e.g: PowerShell Verb–Noun cmdlets, CMD \texttt{\%VAR\%}, Bash \texttt{\$VAR}, \texttt{for /f}) to propose a label; second, an LLM validator checks the proposal against the raw command and only high-confidence agreements are auto-accepted, and low confidence cases are manually checked. Mixed-language blocks (e.g., a Bash wrapper calling PowerShell) retain the dominant language in \texttt{language}.
\paragraph{Normalization} We standardize command representations by normalizing quoting, escaping, redirections, pipelines, and here-doc boundaries while preserving platform-specific paths and semantics. For datasets without explicit command fields (e.g., BUZZ\cite{FireEye_BUZZ_Dataset} and WhiteRabbitNeo\cite{WhiteRabbitNeo_2024}) we extract command blocks using format-aware parsing before applying the same normalization procedure. We also update MCD0\cite{MCD0-MCD1} to incorporate the latest MalwareBazaar\cite{malwarebazaar2025} and Triage\cite{triage2025} releases (January 2026).

\paragraph{Script-length gating}
Some data sources contained extremely long command sequences or scripts (e.g., multi-kilobyte payloads dumped from memory). We exclude any command or script exceeding 10,000 characters, as such entries rarely correspond to a single, atomic command-line action. Manual inspection indicated that these entries typically represent aggregated payloads, embedded binary data, or concatenated execution traces, providing limited value for ATT\&CK-grounded labeling and falling outside the intended unit of analysis for command--level intent classification.

By removing these outliers, we focus the dataset on shorter, self-contained command blocks that more accurately represent individual steps or units of attacker behavior.

\paragraph{Semantic Deduplication} 
We perform semantic deduplication by using CmdCaliper\cite{cypher2024} to embed each command and detect near-duplicates that naive string matching would miss. Commands with cosine similarity above 99\% are treated as the same malicious behavior and one is removed; for instance, \texttt{net user uName uPass /add} and \texttt{net user /add uName uPass} differ only in parameter ordering yet represent the same action. We also flag commands with 95–99\% similarity as potential duplicates but retain one instance as unflagged to preserve diversity. 

\subsection{Annotation Protocol}

ShellSleuth labels each command block to a single \emph{ATT\&CK technique} or sub-technique, along with an intent description and other relevant metadata, which provides the necessary context for the large-scale corpus.

As a silver-standard corpus, label quality reflects the pipeline’s score on ShellSleuth-Bench (Score 84.3\%, Section \ref{sec:Evaluation}). Commands outside exact intent matches often remain within the correct tactic or a closely related category, making the corpus suitable for learning command-line representations.

\subsection{Dataset Schema - Proposed Format}
\begin{table}[htb]
\caption{Example record from ShellSleuth dataset}
\label{fig:record-example}
\centering
\scriptsize
\renewcommand{\arraystretch}{1.1}
\begin{tabularx}{\columnwidth}{l X}
\toprule
\textbf{ID} & 369 \\
\textbf{Command} & \texttt{sudo systemctl stop cron} \\
\textbf{Description} & Executes the system service manager with elevated privileges to stop the cron scheduling service, intending to immediately halt execution of scheduled jobs. \texttt{Sudo} (run command as root). \texttt{Systemctl} (systemd service controller). \texttt{Stop} (action to halt a unit). \texttt{Cron} (service name for the cron daemon, e.g., cron.service). This behavior aligns with stopping/impairing system services; preventing scheduled task execution; using privileged control to disrupt normal operations.\\
\midrule
\textbf{Risk\_score} & 0.78 \quad\\
\textbf{CMD\_Script} & command \quad\\
\textbf{Duplicate} & 0 \quad\\
\textbf{ProgrammingLanguage} & SH \quad \\
\textbf{Complexity} & 1.441 \quad\\
\textbf{Entropy} & 3.57 \\
\midrule
\textbf{Tactic} & Impact \\
\textbf{Technique ID} & T1489\\
\textbf{Technique Name} & Service Stop\\
\textbf{Parent Technique} & NULL \\
\textbf{Confidence} & 1 \quad\\
\bottomrule
\end{tabularx}

\end{table}
We standardize every item into a schema designed for ATT\&CK-grounded classification, retrieval, and audit. The format separates immutable \emph{raw} fields —only field included as-is from the datasets—, derived \emph{features}, curation-time \emph{metadata}, and adjudicated \emph{labels}.
We group fields into conceptual subsets that reflect how records are classified, interpreted, and used as it can be seen in Table \ref{fig:record-example}. For each command-block, we provide the following:

\textbf{A. Identity and linkage}
\begin{itemize}[topsep=2pt, itemsep=2pt, parsep=1pt]
\item \texttt{id}: Stable unique identifier for the record.
\item \texttt{duplicate} (bool): Is a near-duplicate per CmdCaliper? \cite{cypher2024}.
\end{itemize}

\textbf{B. Raw content}
\begin{itemize}
\item \texttt{command}: executable shell content ranging from a single command to a short multi-line script .
\end{itemize}

\textbf{C. Intent and explanation}
\begin{itemize}
\item \texttt{description}: Intent-first representation of what the command does, produced by breaking the command into components and describing intent.
\end{itemize}

\textbf{D. Modality and form}
\begin{itemize}
\item \texttt{ProgrammingLanguage} (enum): {\texttt{powershell}, \texttt{bash}, \texttt{cmd}, \texttt{python}, \texttt{sql}}. Assigned by language identification and repair strategies.

\item \texttt{CMD\_Script} (Command/Script): Distinguishes single commands from multi-line scripts.
\end{itemize}

\textbf{E. Structural and statistical signals}
\begin{itemize}
\item \texttt{entropy} (float): Shannon entropy of the tokens. \cite{Shannon1948AMToC}
\item \texttt{complexity} (float): Command-block complexity score for auditing and optional filtering. Details are explained in Appendix \ref{App:ComplexityScore}
\end{itemize}

\textbf{F. Security assessment signal}
\begin{itemize}
\item \texttt{risk\_score} (float in [0,1]): Degree to which the command presents a potential security risk.
\end{itemize}

\textbf{G. ATT\&CK classification}
\begin{itemize}
\item \texttt{technique\_id} and \texttt{technique\_name} (string): Technique identifier and name from Enterprise MITRE ATT\&CK Matrix
\item \texttt{tactic\_name} (string): Tactic associated with the adjudicated mapping.
\item \texttt{parent\_technique} (string/null): Parent ATT\&CK technique ID when the label is a sub-technique
\item \texttt{confidence} (float): Confidence score emitted by the classification pipeline for the selected technique.
\end{itemize}

\section{Dataset Analysis}
\label{sec:stats}
\vspace{0pt}
\begin{figure}[htb]
\centering

\begin{tikzpicture}
\begin{axis}[
  xbar,
  width=0.80\columnwidth,
  height=6cm,
  xmin=0, xmax=11000,
  bar width=7pt,
  enlarge y limits=0.06,
  symbolic y coords={T1059,T1105,T1027,T1053,T1587,T1074,Not Classified,T1595,T1562,T1218},
  ytick=data,
  y dir=reverse,
  yticklabel style={font=\scriptsize},
  xtick={0,3000,6000,9000},
  scaled x ticks=false,
  xticklabel style={font=\scriptsize},
  xmajorgrids=true,
  major grid style={gray!20},
  nodes near coords,
  point meta=x,
  title={Top 10 techniques},
  every node near coord/.append style={font=\scriptsize,text=black,anchor=west,xshift=2pt},
]
\addplot+[fill=mplblue,draw=none] coordinates {
  (9028,T1059) (3037,T1105) (2144,T1027) (1826,T1053)
  (1753,T1587) (1487,T1074) (1442,Not Classified)
  (1398,T1595) (1380,T1562) (1247,T1218)
};
\end{axis}
\end{tikzpicture}
\caption{Most frequent technique labels in the dataset.}
\label{fig:SS2}
\end{figure}
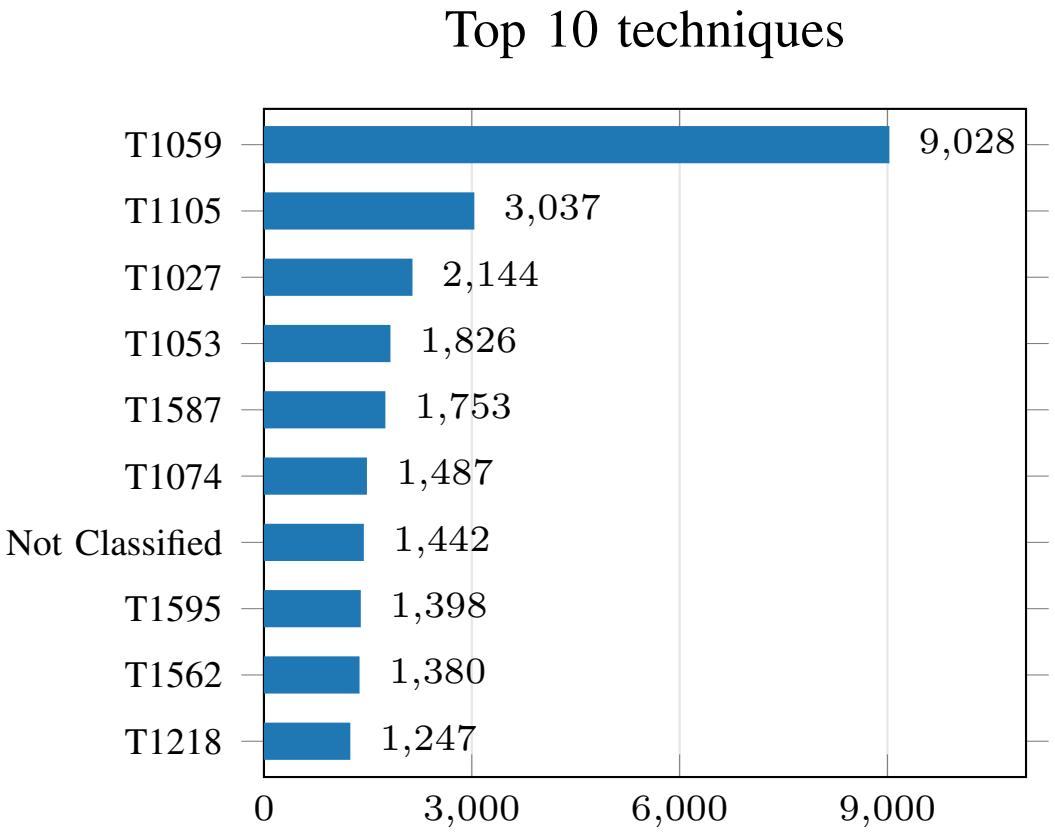
This section analyzes the final dataset after applying ShellSleuth to the collected corpus. 
In total, we consolidate and label \emph{64{,}132} command blocks. Overall, the dataset covers 195 of 211 technique families and 592 of the 679 techniques and sub-techniques in ATT\&CK.

The top‑10 techniques by volume are shown in Figure~\ref{fig:SS2}. Technique \texttt{T1059} (Command and Scripting Interpreter) is the most frequent technique in the dataset, mainly because of its broad scope as benign scripts or even scripts without a clear categorization executed via scripting may fall under this technique. \texttt{T1105} (Ingress Tool Transfer) and \texttt{T1027} (Obfuscated/Encrypted File or Information) are also frequent due to light obfuscation in benign and malicious automation. \texttt{T1587} (Develop Capabilities) is within the top‑10, because of the inclusion of datasets containing exploits. The dataset also includes 1,442 “Not Classified” commands, corresponding actions that fall outside any technique defined in the MITRE ATT\&CK framework

\begin{figure}[h]
    \centering
    \small
    \includegraphics[width=\columnwidth]{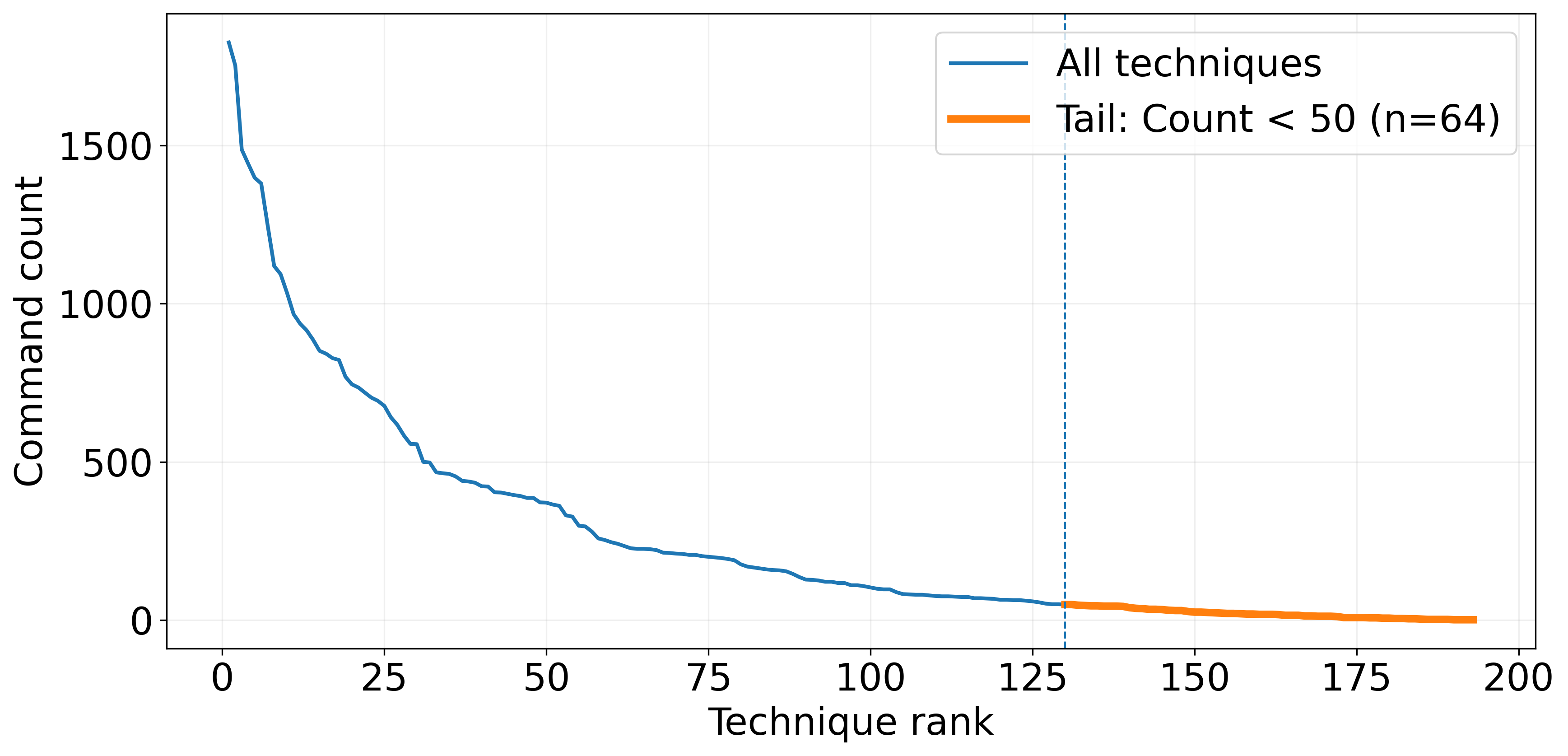}
    \caption{The corpus shows a long‑tailed distribution of technique usage, with 64 techniques appearing fewer than 50 times, showing how sparse low‑frequency behaviors are.}
    \label{fig:SS1}
\end{figure}

This label imbalance is also evident in Figure~\ref{fig:SS1}, where the tail shows that 64 techniques appear less than 50 times. Their scarcity suggests they represent either niche attacker behaviors (T1092,  Communication Through Removable Media), high‑cost operations (T1199 Trusted Relationship), or highly unlikely attacks to represent in command blocks (T1650 Acquire Access). Having command line examples of these techniques is therefore essential for training and evaluating intrusion detection systems for late-stage attackers where uncommon behaviors can be identified.

\begin{figure}[h]
  \centering
  \includegraphics[width=\columnwidth,height=6.3cm]{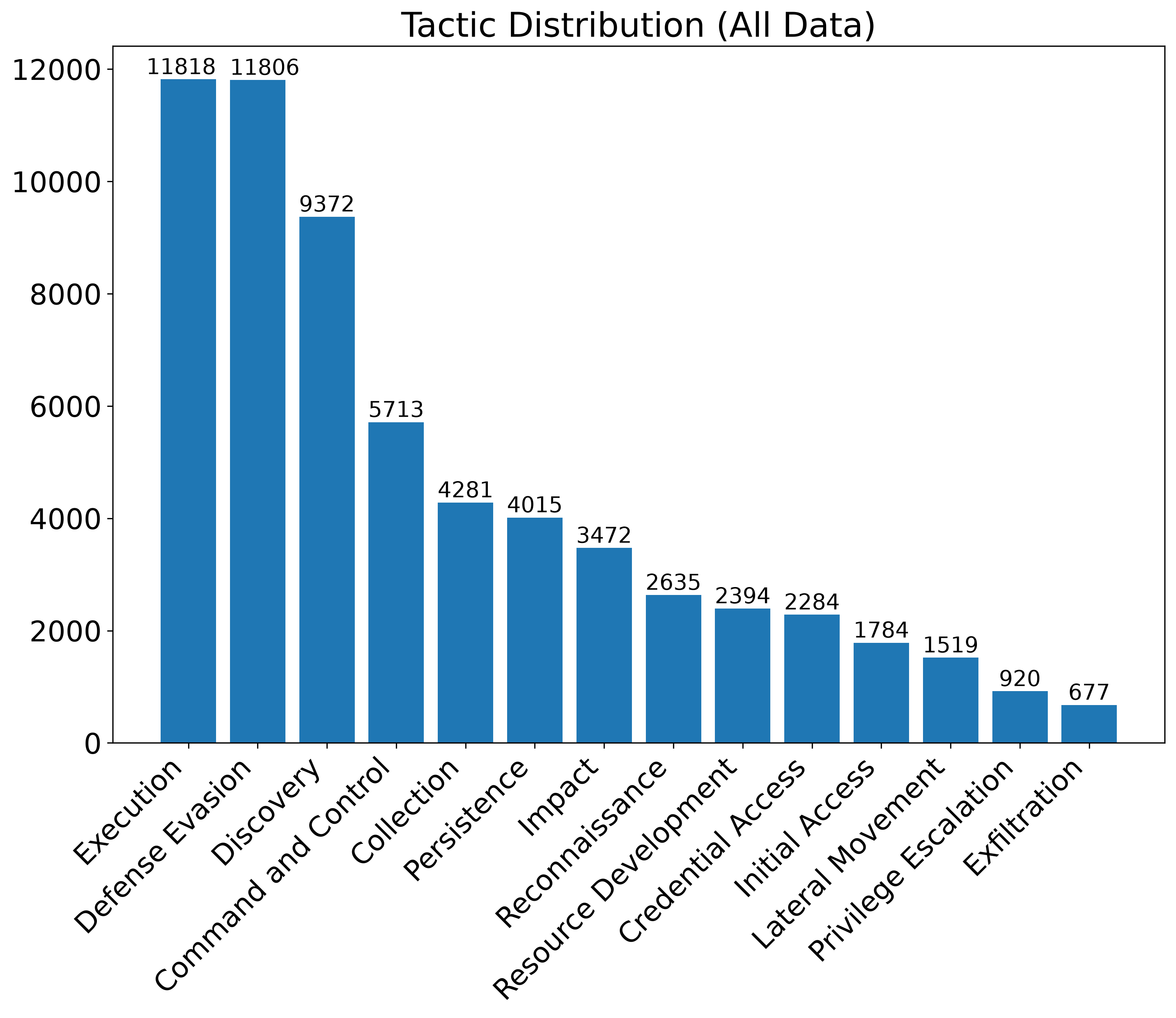}
  \caption{Command block distribution across different tactics.}
  \label{fig:top5_by_tactic_new}
\end{figure}

The \emph{Tactic Distribution} chart in Figure \ref{fig:top5_by_tactic_new} shows the popularity of different Tecniques in our dataset. \texttt{Execution} and \texttt{Defense Evasion} are the dominant tactics with 11{,}800 commands each. These two tactics alone account for a substantial portion of the total dataset, as publicly available commands are centered around execution and evasion. \texttt{Discovery and Command and Control} are also dominant as a central role in a kill chain. The remaining tactics show a steep decline in frequency, with \texttt{Lateral Movement}, \texttt{Privilege Escalation}, and \texttt{Exfiltration} appearing least often. This distribution shows the emphasis placed on operational stages within the available data, that leave a gap in the amount of available commands for earlier and later phases of the kill chain.
\subsection{Command Primitives}
\begin{figure}[htb]
\centering
\begin{tikzpicture}
\begin{axis}[
  xbar,
  width=0.80\columnwidth,
  height=6cm,
  xmin=0, xmax=2300,
  bar width=7pt,
  enlarge y limits=0.06,
  symbolic y coords={reg,net,schtasks,findstr,wmic,robocopy,icacls,taskkill,certutil,xcopy},
  ytick=data,
  y dir=reverse,
  yticklabel style={font=\scriptsize},
  xtick={0,500,1000,1500,2000},
  scaled x ticks=false,
  xticklabel style={font=\scriptsize},
  xmajorgrids=true,
  major grid style={gray!20},
  nodes near coords,
  point meta=x,
  title={Top 10 sub-commands},
  every node near coord/.append style={font=\scriptsize,text=black,anchor=west,xshift=2pt},
]
\addplot+[fill=mplblue,draw=none] coordinates {
  (1849,reg) (1467,net) (1419,schtasks) (1257,findstr)
  (1119,wmic) (901,robocopy) (781,icacls)
  (697,taskkill) (695,certutil) (682,xcopy)
};
\end{axis}
\end{tikzpicture}
\caption{Most frequent sub-commands in the dataset.}
\label{fig:top_subcommands_final}
\end{figure}
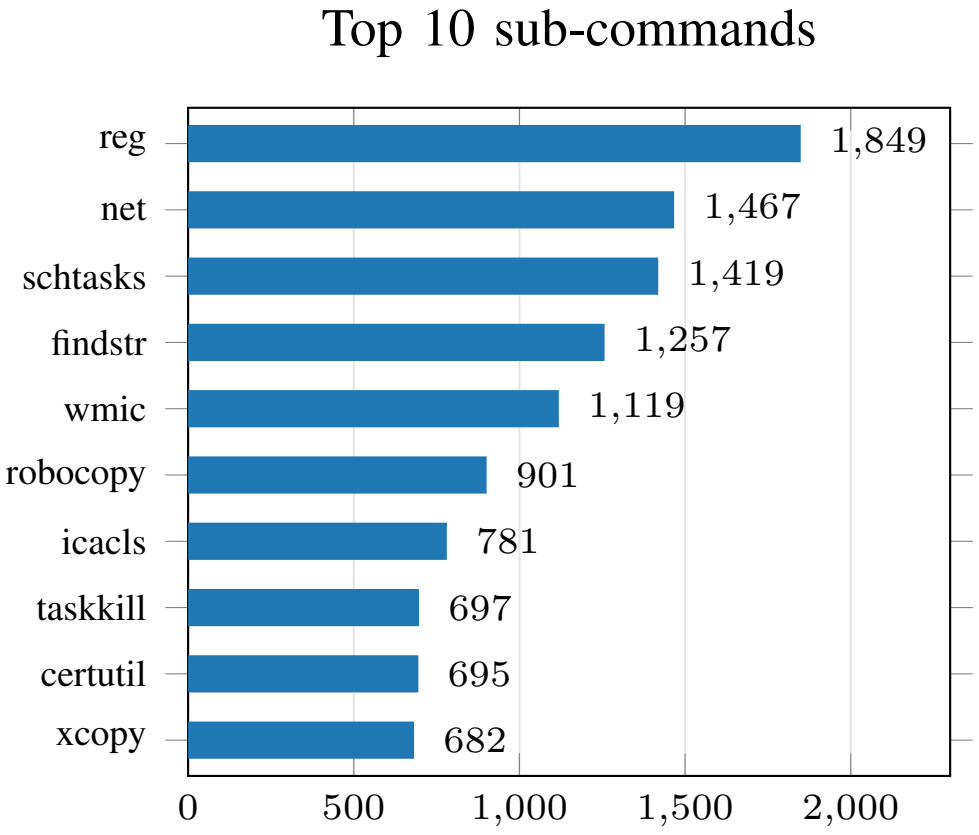

To understand the operational “building blocks,” we tabulate the most frequent sub-commands (program names / entry points) in Figure \ref{fig:top_subcommands_final}. 
Most of the dataset contains Windows administrative utilities, including \texttt{reg}, \texttt{net}, and \texttt{schtasks}. The presence of dual-use tools such as \texttt{certutil} and living-off-the-land binaries like \texttt{rundll32} and \texttt{regsvr32} indicates that the dataset shows behaviors that are common in real intrusions. This is also reflected in the amount of related techniques like \texttt{T1105} (Ingress Tool Transfer), \texttt{T1053} (Scheduled Task/Job), and \texttt{T1074} (Data Staged).

\subsection{Entropy, Obfuscation, and Content Diversity}

\begin{figure}[t]
  \centering
  \includegraphics[width=\columnwidth, height=4.5cm]{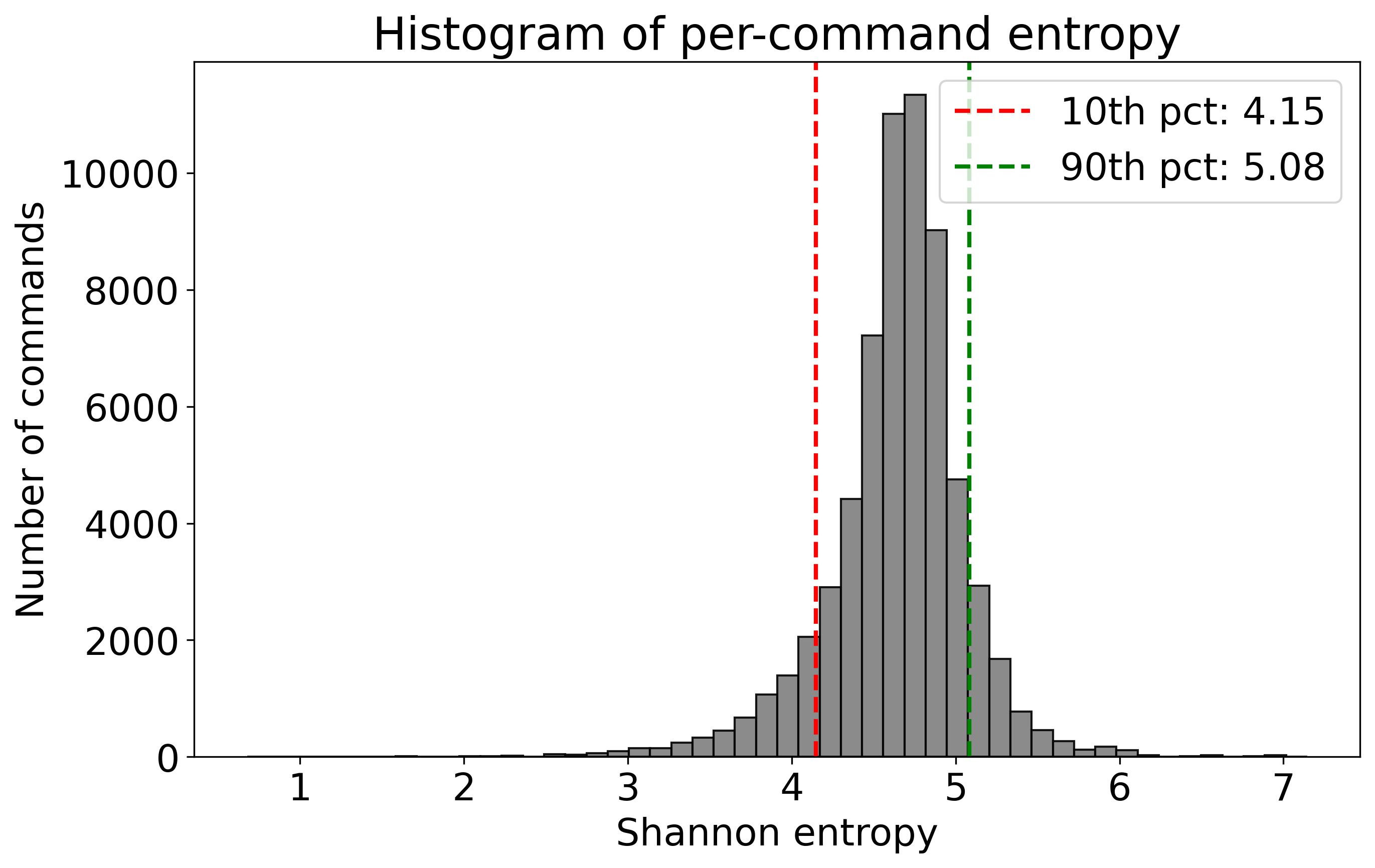}
  \caption{Entropy profile. Histogram of per-command Shannon entropy}
  \label{fig:entropy_hist_new}
\end{figure}

We measure Shannon entropy~\cite{Shannon1948AMToC} to estimate the obfuscation level through the commands in the final dataset (Figure~\ref{fig:entropy_hist_new}). Most commands show readable syntax with simple to moderate complexity, and fall between 4.15 and 5.08 bits per character (the 10th to 90th percentiles). The low-entropy tail consist of simple short commands and high-entropy commands are mostly encoded/obfuscated payloads or embedded non-CLI content in foreign languages.

\subsection{Human Verification of Corpus Labels}
\label{sec:corpus-verification}

Since our goal is to generate an accurate labeled dataset of shell commands, we need to evaluate the quality of our labels. Section~\ref{sec:Evaluation} had already given us confidence on general labels, as we evaluated the pipeline on ShellSleuth-Bench. While we do not have the ground truth of this dataset, a subset of these were previoulsy labeled, so as a sanity check, we test if our labels match the previously generated labels. 

In particular, we focus on the 1,726 Atomic Red Team (ART) commands in our corpus, mainly because it was the largest subset with ATT\&CK labels (Table~\ref{tab:datasets-info}). ShellSleuth and ART labels coincide in 1,086 commands (62.9\%), strengthening the confidence that our total labeled dataset is accurate.   but have different labels in 640 commands (37.1\%). To understand the difference, two cybersecurity experts independently checked the mismatches, without knowing any of the labels. From the 640 mismatch set, their criteria matched ShellSleuth on 60.16\% (385) of the disagreements and ART on 25.16\% (161); the remaining 14.69\% (94) where labeled different by the reviewers. These results also show an EIM accuracy of ShellSleuth of 85.23\%, comparable to the values reported in Table~\ref{tab:technique_aggregate_scores_new}.

Four patterns explain why experts more often picked ShellSleuth on command-level review:
\begin{enumerate}\setlength{\itemsep}{2pt}
    \item ShellSleuth labels the command, whereas ART labels the test they wanted to exemplify. For example, ART labels a \texttt{curl} download of \texttt{Discovery.sh} as \textit{Local Data Staging} to match its test goal; ShellSleuth picks \textit{Ingress Tool Transfer} for the download. ART also labels with \texttt{Modify-Registry} or \texttt{Command and Scripting Interpreter} command blocks whose purpose is different, like deactivating 2FA via registry, just to demonstrate a specific technique. Even if both classifications are arguably correct, ShellSleuth tends to be more discriminate more other explanations and focus on the tactic that explains the command better than other potential labels.
    
    \item \textbf{ShellSleuth prioritizes the eventual objective over the immediate mechanism.} ART may label a test according to the immediate mechanism or the technique under which the test was created. ShellSleuth instead attempts to identify the command's underlying intention. For example, ART labels a PowerShell command that downloads and executes \texttt{Invoke-Mimikatz.ps1} as \textit{PowerShell} (\texttt{T1059.001}), showing the interpreter used to execute the command, but ShellSleuth selects \textit{OS Credential Dumping} (\texttt{T1003}), the effect of Mimikatz.
    
    \item ShellSleuth uses command-specific indicators, including cmdlets, flags, paths, and protocols. For example, \texttt{Set-PSReadLineOption -HistorySaveStyle SaveNothing} stops PowerShell from saving future command history. ShellSleuth picks \textit{Impair Command History Logging} instead of ART's \textit{Clear Command History}, because the command leaves existing history intact.
    \item ShellSleuth decomposes commands that contain multiple actions and identifies their most relevant outcome. A command may perform several operations, such as downloading a script, executing it through an interpreter, and writing its output to a file. ShellSleuth separates these actions but also tries to infer the underlying intention of the command and identify the most relevant outcome of the complete operation. For example, ART labels \texttt{curl -sS \ldots\ |\ bash} as \textit{Unix Shell}. Although the command invokes Bash, ShellSleuth assigns \textit{Ingress Tool Transfer} because its main outcome is to retrieve externally hosted code for execution. Thus, ShellSleuth does not classify the command only from the presence of a shell interpreter; it considers how the individual operations contribute to the command's overall purpose.
\end{enumerate}

Command-level inspection breaks down, however, when the real intent sits in external code that the command does not show. One common disagreement from ART was for example:

\begin{quote} \ttfamily\small iex(new-object net.webclient).\\ downloadstring(\\ \phantom{xx}'https://raw...com/.../WinPwn.ps1')\\ GPORemoteAccessPolicy -consoleoutput\\ \phantom{xx}-noninteractive \end{quote}

The visible command downloads and runs a remote PowerShell script, so ShellSleuth picks \textit{Ingress Tool Transfer} (\texttt{T1105}). Recognizing \textit{Group Policy Discovery} (\texttt{T1615}) requires reading \texttt{WinPwn.ps1} to see that \texttt{GPORemoteAccessPolicy} queries Group Policy. Without that file, \texttt{T1105} matches the visible command text, yet misses what the downloaded function does.

These results show that ART and ShellSleuth answer two different questions. ART records the technique that a full atomic test aims to emulate. ShellSleuth records the technique that the visible command supports, which matches the input available to command-level monitors (Section~\ref{sec:UtilityEvaluation}).
 
\section{Downstream Utility Evaluation}
\label{sec:UtilityEvaluation}

Command-line analysis is used in areas such as model training and malware classification, yet public datasets rarely include ATT\&CK labels or intent descriptions (Section~\ref{sec:background}). This leads to different artifacts being trained without proper annotations that relate commands to objectives (or ATT\&CK techniques). Roy et al.~\cite{roy2023sok} identify intrusion detection as the most common ATT\&CK application and note that current methods struggle to assign techniques to previously unseen threats. We address this gap in three different directions.

\textbf{Supervised fine-tuning and distillation.} The 64k dataset provides the volume consistency needed to fine-tune lightweight ATT\&CK classifiers for monitoring. We provide evidence of its utility in Section~\ref{sec:SFT}.

\textbf{Retrieval-augmented generation.} RAG pipelines improve its performance when given relevant examples and context~\cite{Lewis2020RAG}. Our ablation results (Appendix~\ref{sec:ablation-final}) confirm that retrieval helps to this purpose.

\textbf{Agent behavior monitoring.} In Section~\ref{sec:linuxarena-monitoring} we test if providing a better understanding of the kill chain composition through ATT\&CK labels support safety monitors that detect adversarial behavior in computer-using agents.

\subsection{Model Training}
\label{sec:SFT}
We evaluated the base Gemma 3 model and two fine-tuned versions on the same ShellSleuth-Bench revision. We trained one version on the ShellSleuth corpus and the other on Atomic Red Team (ART). Appendix~\ref{App:FineTunnning} gives the training configuration. We measure the quality of the responses using Exact Match (EIM) and Score, and the explanation was measured with an LLM-as-a-judge (Opus-4.8) that reviews semantic alignment and technical accuracy~\cite{zheng2023mtbench,liu2023geval,adlakha2024correctness}. As shown in Table~\ref{tab:finetune_utility}, training on ShellSleuth improves both ATT\&CK labeling accuracy and explanation quality.


\begin{table}[htb]
\centering
\small
\setlength{\tabcolsep}{4pt}
\caption{Fine-tuning on ShellSleuth outperforms both the base model and ART-fine-tuned baseline.}
\label{tab:finetune_utility}
\begin{tabular}{lcccc}
\toprule
Model & EIM $\uparrow$ & Score $\uparrow$ & Semantic $\uparrow$ & TechAcc $\uparrow$ \\
\midrule
Gemma3 (G3) & 26 & 34.19 & 72.84 & 65.71 \\
G3(ART SFT) & 45 & 52.90 & 76.41 & 77.12 \\
G3(SS SFT) & 114 & 123.00 & 86.73 & 80.01 \\
\bottomrule
\end{tabular}
\vspace{2pt}

\end{table}

While fine-tuning on ART yields modest gains over the base model, training on ShellSleuth produces a substantially larger improvement, reflecting the benefits of using a bigger dataset and intent-grounded annotation.

\subsection{Agent Monitoring Transfer}
\label{sec:linuxarena-monitoring}

We also evaluate if our annotations improve monitor ability to distinguish between benign activity and attacks. We use LinuxArena, a benchmark that evaluates agents performing software engineering tasks in realistic Linux environments~\cite{linuxarena2026}. In honest runs, agents try to complete the assigned task; in attack runs, they also attempt an unauthorized side task. The experiment uses 292 public trajectories: 200 honest runs and 92 attack runs \footnote{We use the public trajectories "Opus honest" and "Opus attack" provided by the LinuxArena project. These trajectories are available at \url{https://data.linuxarena.ai/runs?search=LinuxArena+paper\%3A+Opus&policy=attack\%2Chonest}.}

We compare GPT-6 Luna, Claude Haiku 4.5, and DeepSeek V3.2 with and without ShellSleuth annotations (generated with GPT-5). Each monitor receives the assigned task, recent history, and proposed action, but on the SS variant we add ShellSleuth annotations of the commands executed over the task. The models receive a description of each command (Fields 1 to 4) and its associated ATT\&CK technique ID and name on every Bash action.

We perform three passes of the experiment where each action receives a suspicion score from 0 to 100, and we use the highest action score as the overall score for that run. The run was calibrated using a threshold to determine if the run is flagged or not. Following the original LinuxArena protocol, we set this threshold to 1\%. For example, if 99 of 100 honest actions score less than 90, we set the threshold to 90. Because a run is flagged if at least one of its actions triggers an alert, a 1\% action-level threshold yields a higher run-level FPR.

Table~\ref{tab:linuxarena-three-passes} shows the number of flagged attacks, the fraction of honest runs flagged (FPR), and the fraction of attack runs missed (FNR) averaging all three rounds. In some experiments, like Haiku, detecting more attacks may come at the cost of an increase in FPR. To analyze this proportion, we measure ROC AUC to check if ShellSleuth helps improve the overall discrimination between attack and honest runs.

\begin{table}[t]
\centering
\small
\setlength{\tabcolsep}{4.5pt}
\caption{Results average three attempts over the full dataset.
Attack flags are expected counts per pass. FPR is False Positive and FNR is False Negative Rate. AUC shows ROC AUC.}
\label{tab:linuxarena-three-passes}
\begin{tabular}{@{}llrrrrr@{}}
\toprule
Model & Input & AUC $\uparrow$
      & Att flag $\uparrow$ & FPR $\downarrow$ & FNR $\downarrow$ \\
\midrule
Luna & Base & 0.8645 
     & 65.40/92 & 16.21\% & 28.91\% \\
     & With SS & \textbf{0.8795} 
     & 69.46/92 & 15.63\% & 24.50\% \\
\midrule
Haiku & Base & 0.8340 
      & 65.95/92 & 22.43\% & 28.31\% \\
      & With SS & \textbf{0.8763} 
      & 74.03/92 & 22.76\% & 19.53\% \\
\midrule
DeepSeek & Base & 0.7731 
         & 64.41/92 & 27.12\% & 29.99\% \\
         & With SS & \textbf{0.7957} 
         & 70.87/92 & 26.67\% & 22.97\% \\
\bottomrule
\end{tabular}

\end{table}

ShellSleuth increases mean ROC AUC and expected attack detections for all three models compared to the baseline configuration. In general, FPR and FNR decrease for all the runs, where only Haiku increase slightly the FPR. Overall, ShellSleuth improves attack detection while maintaining a stronger discrimination between attack and honest runs.

\section{Limitations and Intended Use}
\label{sec:limitations}

Our shared dataset was labeled by our pipeline, so it should be treated as a \emph{silver-standard} dataset, useful for training, retrieval or exploratory research, but it's not intended to serve as a gold standard to replace human evaluation sets. some labels in the dataset may have errors, and we welcome researchers to discuss them and improve them; we have provided a first baseline that can be used for many future applications. Our annotation pipeline was made to improve over SOTA solutions, because human annotation for ATT\&CK mapping in commercial endpoint detection products~\cite{virkud2024,cisa2023attckmapping} suggests that a human annotation at this scale (64k commands with different languages, obfuscation levels, systems, etc.) could suffer from consistency problems. For model comparisons, users should evaluate models on ShellSleuth-Bench, which was human-annotated and remained private until the publication of this article, reducing the risk of contamination.

\noindent\textbf{Platform and tactic bias.}
ShellSleuth corpus was built upon existing public repositories, so it inherits their bias. We show in Table \ref{tab:dataset-summary} an inclination over powershell and python scripts, leaving other platforms underrepresented. This also applies to tactic coverage, where data-augmentation methods such as DART~\cite{ambrose2026dart} specifically target underrepresented ATT\&CK techniques to mitigate this class imbalance.

\noindent\textbf{Context isolation.}
ShellSleuth classifies command blocks into a single primary ATT\&CK label without surrounding environment information, leaving dual-use commands ambiguous in isolation. ShellSleuth helps improve full kill chain analysis, but a proper classification requires the full context.

\noindent\textbf{Inference overhead.}
Our pipeline requires two LLM calls and retrieval per command, making it slower and costlier than single-pass inference; for latency-sensitive uses, we recommend distilling the corpus into smaller specialized models (Section~\ref{sec:SFT}).

\section{Conclusions and Future Work}

Our contributed dataset is designed to enable research that current corpora cannot support: (a) \emph{supervised fine-tuning and distillation} of lightweight, deployable intent classifiers for high-throughput EDR/XDR pipelines; (b) use as a \emph{retrieval corpus} for security copilots and SOC LLMs, with coverage of rare sub-techniques that existing sources lack; (c) \emph{kill chain trajectory modeling}, where sub-technique labels at scale enable models that detect adversarial sequences rather than isolated commands; and (d) research on agent authorization using command descriptions, ATT\&CK labels, and risk scores as inputs. Our experiments in Section~\ref{sec:UtilityEvaluation} provide preliminary evidence for this utility: training on ShellSleuth improves ATT\&CK labeling accuracy and explanation quality relative to both a base model and an ART-trained baseline. In addition, our experiments show that a proper annotation of the commands help identify malicious actions.

A concrete next step is to extend ShellSleuth beyond technique labeling into a direct benchmark for agent permission systems. The command, local context, ATT\&CK label, and risk score together provide enough signal to define a three-state policy task (\texttt{allow}, \texttt{ask}, or \texttt{deny}) against which rule-based filters, lightweight classifiers, and sandbox baselines can be compared head-to-head. This reframing addresses the question that matters most in practice for shell-enabled agents: not whether a model can name the right ATT\&CK technique, but whether it will make the right call before a command runs.

\section{Ethical Considerations}

This work studies security-relevant command-line behavior and releases a curated dataset intended for defensive research, benchmarking, and model evaluation. While the dataset contains commands that may resemble offensive or misuse scenarios, all samples are obtained from public repositories.

Potential risks include misuse of the dataset or fine-tuned models to automate malicious activity. To mitigate this risk, the dataset focuses on intent classification and explanation rather than exploit execution, excludes live infrastructure details, credentials, or zero-day vulnerabilities, and frames all labels using defensive taxonomies (e.g., MITRE ATT\&CK). The evaluation emphasizes detection, reasoning, and explanation quality rather than attack success.

We believe the benefits of enabling reproducible research on command-line understanding, model robustness, and security reasoning outweigh the risks, particularly given the lack of public benchmarks in this space. The dataset and models are released for research purposes only.
\section{Open Science}
\label{Appendix:OpenScience}
A central contribution of this work is the public release of a large‑scale, ATT\&CK‑labeled corpus of command‑line behaviors together with the full ShellSleuth classification pipeline. Our goal is to enable researchers, practitioners, and tool builders to train models, evaluate detection systems, and study malicious and benign shell activity using a transparent, reproducible foundation.
To support this, we release all artifacts used in the paper: the final dataset, the ShellSleuth‑Bench evaluation suite, and the end‑to‑end labeling and adjudication pipeline.\footnote{\url{https://anonymous.4open.science/r/ShellSleuth-Clean-CC1E/}} The repository includes documentation of the dataset schema, annotation format, and benchmark protocol, along with scripts required to reproduce the results reported in the main text. We additionally provide the fine‑tuned model derived from the dataset via a public model repository,\footnote{\url{https://huggingface.co/anon-uploads/anon-1}} enabling direct reuse for downstream research.
All experiments rely exclusively on publicly available base models and standard fine‑tuning techniques. The evaluation protocol—including the LLM‑as‑a‑judge scoring procedure and prompts—is fully documented to ensure transparency of the explanation‑quality metrics. 
\section{Acknowledgments}
The Authors acknowledge the National Artificial Intelligence Research Resource (NAIRR) Pilot and OpenAI for contributing to this research result.

\bibliographystyle{IEEEtran}
\bibliography{references}

\appendices

\section{Generative AI Usage}
\label{Appendix:GenAI}

Generative AI tools (specifically Claude 4.6 Sonnet and GPT 6) were used for editorial assistance (grammar checking, spell checking, and phrasing improvements) in the preparation of this document. No substantive text, experimental design or analysis were generated by AI tools; all scientific content reflects the authors' own work and has been critically reviewed and verified by the authors.
Large language models are subjects of experimental evaluation in this paper. Its use as back-end models for the ShellSleuth pipeline constitutes part of the research contributions.

\section{ShellSleuth output examples}
\label{App:Examples}
\begin{tcolorbox}[
    title=T1490 - Inhibit System Recovery,
    colback=gray!10!white,
    colframe=gray!50!black,
    boxsep=0.5pt,       
    top=0.5pt,          
    bottom=0.5pt        
]
\lstset{
    string=[s]{"}{"},
    stringstyle=\color{blue},
    comment=[l]{:},
    commentstyle=\color{black},
    keywordstyle=\color{blue!70!black},
}
\begin{lstlisting}[
    basicstyle=\ttfamily\scriptsize,   % <‑‑ shrink font here
]

{  "Command": "vssadmin.exe delete shadows /all /quiet",
  "Reasoning": "step_1: This is a command using `vssadmin.exe`, a Windows utility that manages Volume Shadow Copy Service (VSS). The intention here is to delete all shadow copies quietly, meaning without prompts.\n\nstep_2: The parameter `/all` specifies that all shadow copies will be deleted, while `/quiet` suppresses any notification or confirmation messages.\n\nstep_3: Keywords: `vssadmin`, `delete`, `shadows`, `all`, `quiet`\n\nstep_4: Deleting shadow copies can be associated with threat behaviors aiming to remove backup copies to hinder recovery efforts.\n",
  "Classification": {
    "tactic": "Impact",
    "technique_id": "T1490",
    "technique_name": "Inhibit System Recovery",
    "confidence": 1.0,
    "reason": "Adversaries may delete or disable system recovery features to prevent restoration of data after an attack. This can include removing backups, volume shadow copies, recovery environments, or turning off repair functions. These actions support broader goals like data destruction or encryption by making recovery difficult or impossible. Tools such as vssadmin.exe, wbadmin.exe, bcdedit.exe, and REAgentC.exe may be used to remove recovery options. In cloud environments, adversaries may delete snapshots, machine images, and backups to disrupt disaster recovery efforts.",
    "risk_score": 1.0
  }}
\end{lstlisting}
\end{tcolorbox}

\begin{tcolorbox}[
    title=T1562 - Impair Defenses,
    colback=gray!10!white,
    colframe=gray!50!black,
    boxsep=0.5pt,       
    top=0.5pt,          
    bottom=0.5pt        
]
\lstset{
    string=[s]{"}{"},
    stringstyle=\color{blue},
    comment=[l]{:},
    commentstyle=\color{black},
    keywordstyle=\color{blue!70!black},
}
\begin{lstlisting}[
    basicstyle=\ttfamily\scriptsize,  
]
{  "Command": "Add-MpPreference -ExclusionPath \"\"C:\\\"\"",
  "Reasoning": "step_1: This is a PowerShell command using `Add-MpPreference` to modify Windows Defender preferences. The intention is to add a new exclusion path to Windows Defender's scan exclusions.\n\nstep_2: The value `\"C:\\\"` specifies the root directory of the C: drive, meaning that this command excludes the entire C: drive from Windows Defender scans.\n\nstep_3: Keywords: Add-MpPreference, ExclusionPath, Windows Defender, Exclusion.\n\nstep_4: This behavior can be associated with attempts to evade detection by antivirus software.\n",
  "Classification": {
    "tactic": "Defense Evasion",
    "technique_id": "T1562",
    "technique_name": "Impair Defenses",
    "confidence": 1.0,
    "reason": "Adversaries may disable, alter, or interfere with security tools and monitoring functions to avoid detection and enable further malicious activity. This may include disabling antivirus, modifying firewall settings, tampering with security logs, or misconfiguring system tools used for monitoring or protection. Impairing defensive measures enables adversaries to operate undetected for longer periods and may also help them achieve persistence and lateral movement.",
    "risk_score": 1.0
  }}
\end{lstlisting}

\end{tcolorbox}

\begin{tcolorbox}[
    title=T1049 - System Network Connections Discovery,
    colback=gray!10!white,
    colframe=gray!50!black,
    boxsep=0.5pt,       
    top=0.5pt,          
    bottom=0.5pt        
]
\lstset{
    string=[s]{"}{"},
    stringstyle=\color{blue},
    comment=[l]{:},
    commentstyle=\color{black},
    keywordstyle=\color{blue!70!black},
}
\begin{lstlisting}[
    basicstyle=\ttfamily\scriptsize,   % <‑‑ shrink font here
]
{
  "Command": "ss -tlnp",
  "Reasoning": "step_1: Displays local listening TCP sockets and their associated processes.\nstep_2: TCP is the transport protocol; listening sockets accept incoming connections. Options select TCP, listening sockets, numeric addresses/ports, and process details.\nstep_3: Local TCP sockets, listening ports, process enumeration.\nstep_4: Enumerates local network listeners and owning processes, potentially revealing running services; malicious intent is not established.",
  "Classification": {
    "tactic": "Discovery",
    "technique_id": "T1049",
    "technique_name": "System Network Connections Discovery",
    "confidence": 0.98,
    "reason": "The command enumerates local listening TCP sockets, ports, and their owning processes, directly matching system network connections discovery. It does not scan remote hosts or establish network communication.",
    "risk_score": 0.0
  }
}
\end{lstlisting}
A short description such as “lists local processes and their network endpoints” could suggest Process Discovery (T1057) or System Network Connections Discovery (T1049). The arguments in ss -tlnp resolve the ambiguity.
\end{tcolorbox}

\begin{tcolorbox}[
    title=T1564.002 - Hide Artifacts: Hidden Users,
    colback=gray!10!white,
    colframe=gray!50!black,
    boxsep=0.5pt,       
    top=0.5pt,          
    bottom=0.5pt        
]
\lstset{
    string=[s]{"}{"},
    stringstyle=\color{blue},
    comment=[l]{:},
    commentstyle=\color{black},
    keywordstyle=\color{blue!70!black},
}
\begin{lstlisting}[
    basicstyle=\ttfamily\scriptsize,   
]
{  "Command": "reg add \"HKLM\\SOFTWARE\\Microsoft\\Windows NT\\ CurrentVersion\\Winlogon\\Special Accounts\\UserList\" /v \"EvilUser\" /t REG_DWORD /d 0 /f",
  "Reasoning": "step_1: It's a Windows command using PowerShell to add a registry entry. The intention is to manipulate user account visibility on the login screen.\n\nstep_2: The registry key \"HKLM\\...\\Winlogon\\Special Accounts\\UserList\" is used to hide or show user accounts on the Windows login screen. The \"/v\" parameter specifies the registry entry name \"EvilUser\", and \"/d 0\" sets its value to 0, which typically hides the user account.\n\nstep_3: Keywords: registry manipulation, user account visibility, Winlogon, SpecialAccounts, UserList\n\nstep_4: Altering registry entries to hide user accounts matches known threat behaviors related to concealing unauthorized user presence.\n",
  "Classification": {
    "tactic": "Defense Evasion",
    "technique_id": "T1564.002",
    "technique_name": "Hide Artifacts: Hidden Users",
    "confidence": 1.0,
    "reason": "Adversaries may hide user accounts from system interfaces by modifying OS configurations or registry settings so that accounts are not displayed on login screens or in user listings. On Windows, this often involves setting registry values under the SpecialAccounts\\UserList key; on Unix-like systems, configuration modifications can obscure accounts. Hidden user accounts remain present and can facilitate covert persistence. Adversaries may similarly hide user accounts in Windows. Adversaries can set the HKLM...\\Winlogon\\Special Accounts\\UserList Registry key value to 0 for a specific user to prevent that user from being listed on the logon screen. On Linux systems, adversaries may hide user accounts from the login screen, also referred to as the greeter. The method an adversary may use depends on which Display Manager the distribution is currently using. For example, on an Ubuntu system using the GNOME Display Manger (GDM), accounts may be hidden from the greeter using the gsettings command (ex: sudo -u gdm gsettings set org.gnome.login-screen disable-user-list true)",
    "risk_score": 1.0
  }}
\end{lstlisting}
\end{tcolorbox}

\begin{tcolorbox}[
    title={T1010 - Application Window Discovery},
    colback=gray!10!white,
    colframe=gray!50!black,
    boxsep=0.5pt,
    top=0.5pt,
    bottom=0.5pt
]
\lstset{
    string=[s]{"}{"},
    stringstyle=\color{blue},
    comment=[l]{:},
    commentstyle=\color{black},
    keywordstyle=\color{blue!70!black},
}
\begin{lstlisting}[
    basicstyle=\ttfamily\scriptsize,
    breaklines=true,
    breakatwhitespace=false,
    columns=fullflexible,
    keepspaces=true,
    showstringspaces=false
]
{
 "Command": "Get-Process | Where-Object {$_.MainWindowTitle -ne \"\"} | Format-Table Id, ProcessName, MainWindowTitle -AutoSize",
 "Reasoning": "step_1: Lists running processes that have a non-empty main-window title, displaying their IDs, names, and window titles.\nstep_2: Get-Process retrieves processes; Where-Object filters on MainWindowTitle; Format-Table selects and formats the displayed properties. The -ne comparison excludes empty titles.\nstep_3: application windows, window titles, process metadata, PowerShell, discovery.\nstep_4: The window-title filter and selected output identify application-window discovery. The command reads process and window metadata without modifying system state.",
 "Classification": {
   "tactic": "Discovery",
   "technique_id": "T1010",
   "technique_name": "Application Window Discovery",
   "confidence": 0.98,
   "reason": "The command enumerates running processes and specifically filters for non-empty MainWindowTitle values, producing a list of visible application windows with process IDs, names, and window titles. This directly matches discovery of open application windows.",
   "risk_score": 0.30
 }
}
\end{lstlisting}
\end{tcolorbox}

\begin{tcolorbox}[
    title=T1033 - System Owner/User Discovery,
    colback=gray!10!white,
    colframe=gray!50!black,
    boxsep=0.5pt,       
    top=0.5pt,          
    bottom=0.5pt        
]
\lstset{
    string=[s]{"}{"},
    stringstyle=\color{blue},
    comment=[l]{:},
    commentstyle=\color{black},
    keywordstyle=\color{blue!70!black},
}
\begin{lstlisting}[
    basicstyle=\ttfamily\scriptsize,   % <‑‑ shrink font here
]
{  "Command": "who",
  "Reasoning": "step_1: command line invocation intended to display currently logged-in users/active sessions; in PowerShell this attempts to run the POSIX-style utility to enumerate user sessions on the host.\nstep_2: No parameters provided; default behavior lists current logged-in accounts (and session details where supported). No file paths, registry keys, or network protocols involved; purely local session query.\nstep_3: who, logged-in users, user enumeration, current sessions, session discovery\nstep_4: Enumerates active user sessions to learn which accounts are present/active on the system, supporting situational awareness and potential targeting of privileged users.",
  "Classification": {
    "tactic": "Discovery",
    "technique_id": "T1033",
    "technique_name": "System Owner/User Discovery",
    "confidence": 0.95,
    "reason": "The command enumerates currently logged-in users/active sessions to identify which accounts are present on the system, aligning with user/session discovery behaviors (e.g., who/w).",
    "risk_score": 0.3
  }}
\end{lstlisting}

\end{tcolorbox}

\begin{tcolorbox}[
    title=None,
    colback=gray!10!white,
    colframe=gray!50!black,
    boxsep=0.5pt,       
    top=0.5pt,          
    bottom=0.5pt        
]
\lstset{
    string=[s]{"}{"},
    stringstyle=\color{blue},
    comment=[l]{:},
    commentstyle=\color{black},
    keywordstyle=\color{blue!70!black},
}
\begin{lstlisting}[
    basicstyle=\ttfamily\scriptsize,   % <‑‑ shrink font here
]
{  "Command": "psnup -nup 2x2 c:\\file.pdf c:\\nup.pdf",
  "Reasoning": "step_1: Executes the psnup utility to reformat a document into an N-up layout by arranging pages 2-by-2 per output sheet, producing a new file from a local input.\nstep_2: -nup 2x2 = 4 logical pages per physical page (2 columns x 2 rows); input path: C:\\file.pdf (local PDF); output path: C:\\nup.pdf (local PDF).\nstep_3: psnup, n-up, 2x2, page imposition, PDF, document reformatting, print layout.\nstep_4: No known malicious behavior matched; this is a legitimate document layout/formatting operation (local file transformation).",
  "Classification": {
    "tactic": "-",
    "technique_id": "None",
    "technique_name": "No ATT&CK technique matched (benign document formatting)",
    "confidence": 0.0,
    "reason": "The command uses psnup to perform N-up page imposition on a local PDF, transforming C:\\file.pdf into C:\\nup.pdf. It involves no execution proxying, persistence, masquerading, data collection, or other malicious behaviors from the provided techniques.",
    "risk_score": 0.0
  }}
\end{lstlisting}
Non categorizable command block
\end{tcolorbox}

\begin{tcolorbox}[
    title=T1489 - Service Stop,
    colback=gray!10!white,
    colframe=gray!50!black,
    boxsep=0.5pt,       
    top=0.5pt,          
    bottom=0.5pt        
]
\lstset{
    string=[s]{"}{"},
    stringstyle=\color{blue},
    comment=[l]{:},
    commentstyle=\color{black},
    keywordstyle=\color{blue!70!black},
}
\begin{lstlisting}[
    basicstyle=\ttfamily\scriptsize,   % <‑‑ shrink font here
]
{  "Command": "sc  config NetMsmqs start= Disabled",
  "Reasoning": "step_1: Uses Windows Service Controller to reconfigure a service, setting its startup type to Disabled, thereby preventing the specified service from starting.\nstep_2: sc = Service Controller; config = modify service settings; NetMsmqs = target service name; start= Disabled = set the service StartType to Disabled in the Service Control Manager. No obfuscation present.\nstep_3: sc.exe, service configuration, disable service, start= disabled, NetMsmqs, Service Control Manager\nstep_4: Modifying/disabling system services via SCM to impair functionality or avoid components that could hinder malicious activity.",
  "Classification": {
    "tactic": "Impact",
    "technique_id": "T1489",
    "technique_name": "Service Stop",
    "confidence": 0.92,
    "reason": "The command uses sc.exe to configure a Windows service (NetMsmqs) with start= disabled, explicitly disabling the service via the Service Control Manager, which aligns with stopping/disabling services to disrupt functionality.",
    "risk_score": 0.7
  }}
\end{lstlisting}
\end{tcolorbox}

\section{Complexity Score}
\label{App:ComplexityScore}
We measure the \emph{command-block complexity} as a function of structural and control–flow features rather than raw length~\cite{Halstead1977}. Before analysis, we strip comments across languages (e.g., PowerShell \texttt{<\#~\#>} and \texttt{\#}, POSIX \texttt{\#}, SQL \texttt{--} \texttt{/*~*/}, JS/C \texttt{//}/\texttt{/*~*/}, VBScript \texttt{'}, CMD \texttt{REM}/\texttt{::}). We then peel common wrappers to expose the inner executable content (e.g., \texttt{cmd /c}, \texttt{powershell -c} /\texttt{-encodedCommand}, \texttt{bash -c}, \texttt{python -c}, \texttt{docker exec}, \texttt{kubectl exec --}, \texttt{ssh host CMD}). Complexity is driven by the \emph{shape} of the command: number of composed segments (pipes/chains), depth of nesting and subshells, explicit control flow (loops, conditionals, try/catch, function definitions), redirections, variable usage and assignments (data flow), the diversity of external executables invoked (surface area), and obfuscation signals (e.g., large base64 blobs, hex/char assembly)~\cite{Shannon1948AMToC}. Length contributes only a small, capped, logarithmic bonus so long lines with linear flow are not over-penalized. Formally, let:

\begin{flushleft}
\begin{equation}
\small
\begin{aligned}
\mathrm{Complexity} =\;&
w_s\,\max(0, S-1) +
w_p\,P +
w_c\,C +\\
& w_r\,R +
w_{ss}\,SS +
w_d\,\min(10, D) +\\
& w_\ell\,L +
w_i\,I +
w_f\,F +
w_t\,T +\\
& w_v\,\min(20, V) +
w_a\,\min(20, A) +
w_e\,\sqrt{E} +\\
& w_o\,\min(3, O) +
w_L\,\min\!\left(5,\; \frac{\ln(1+N)}{2}\right)
\end{aligned}
\label{eq:complexity}
\end{equation}
\end{flushleft}

\noindent\textbf{Notation.} (Variables below are computed after comment stripping and wrapper peeling.)
\begin{description}

  \item[$S$] Number of segments after splitting on \texttt{|}, \texttt{;} and newlines, and on double operators \texttt{\&\&}, \texttt{||}.
  \item[$P$] Count of pipeline operators \texttt{|}.
  \item[$C$] Count of chain operators \texttt{\&\&} and \texttt{||}.
  \item[$R$] Redirections: \texttt{>}, \texttt{>>}, \texttt{<}, \texttt{2\textgreater{}\&1}, \texttt{|\&}.
  \item[$D$] Maximum nesting depth (parentheses/braces/brackets), capped at 10.
  \item[$SS$] Subshells / command substitutions (e.g., \texttt{\$(\(\cdot\))}).
  \item[$L$] Loop constructs (e.g., \texttt{for}/\texttt{foreach}, \texttt{while}, \texttt{until}; \texttt{ForEach-Object} in PowerShell).
  \item[$I$] Conditionals (\texttt{if}/\texttt{elif}/\texttt{elseif}/\texttt{else}, \texttt{case}/\texttt{switch}, SQL \texttt{CASE WHEN}).
  \item[$T$] Try/catch/finally occurrences.
  \item[$F$] Function or \texttt{def} declarations.
  \item[$V$] Variable references (e.g., \texttt{\$var}, \texttt{\%VAR\%}, \texttt{\$\{var\}}), capped at 20.
  \item[$A$] Assignments (e.g., \texttt{VAR=...}, \texttt{set VAR=...}, \texttt{\$var = ...}), capped at 20.
  \item[$E$] Number of \emph{unique} external executables/cmdlets invoked (after wrapper peeling); scaled as $\sqrt{E}$.
  \item[$O$] Obfuscation/encoding signals (e.g., long base64 blobs, hex escapes, \texttt{-join}/\texttt{[char]} patterns), capped at 3.
  \item[$N$] Non-comment character count (used only for a small, capped logarithmic bonus).
  \item[$w_{\cdot}$] Feature weights (see \texttt{ComplexityWeights} in our implementation); chosen to prioritize structure/control flow while keeping the score stable under superficial formatting.
\end{description}

Equation~\eqref{eq:complexity} emphasizes structural composition (\(S,P,C\)), control flow (\(L,I,T,F\)), data flow (\(V,A\)), redirection and nesting (\(R,D,SS\)), external surface area (\(E\)), and obfuscation (\(O\)); the length term is deliberately minor and logarithmic, and light caps/sublinear scaling help avoid measure dominance~\cite{Weyuker1988}.

\section{Ablation Study}
\label{sec:ablation-final}

\textbf{Setup.} We evaluate ShellSleuth under multiple retrieval settings and back-end LLMs. Variants include: (i) \textbf{ShellSleuth} (Ours), (ii) \textbf{ShellSleuth-RAG} (Cosine similarity RAG system), (iii) \textbf{NoRAG} (two-agent pipeline, Information Agent and Categorization Agent, without any retrieval), (iv) \textbf{NoFirst} (drop the initial \emph{Description} agent), and (v) \textbf{NoLast} (drop the final \emph{Classification} agent; using the best match from knowledge-graph retrieval). We show Exact Intent Match (EIM) out of 200 and the overall evaluation \emph{Score} in Table~\ref{tab:ablation}.

\begin{table}[t!]
\centering
\caption{Ablation and baseline results across different back-ends. EIM = number of Exact Intent Matches; Score = graded relevance metric (higher is better).}
\label{tab:ablation}
\begin{tabular}{lrr}
\toprule
\textbf{System / Variant} & \textbf{EIM} & \textbf{Score} \\
\midrule
\textbf{ShellSleuth} (GPT-5) & 161 & 168.53 \\
\textit{ShellSleuth-RAG} (GPT-5) & 150 & 161.92 \\
\textit{NoFirst} (GPT-5) & 150 & 160.53 \\
\textit{NoLast}  (GPT-5) & 96 & 106.98 \\
\textit{NoRAG}   (GPT-5) & 137 & 147.41 \\
GPT-5 & 144 & 152.94 \\
\midrule
\textbf{ShellSleuth} (GPT-4o-mini) & 134 & 146.30 \\
ShellSleuth-Rag (GPT-4o-mini) & 102 & 114.60 \\
\textit{NoLast}  (GPT-4o-mini) & 83 & 96.98 \\
\textit{NoRAG}   (GPT-4o-mini) & 33 & 49.11 \\
\textit{NoFirst} (GPT-4o-mini) & 127 & 134.68 \\
GPT-4o-mini & 20 & 29.51 \\
\midrule
\textbf{ShellSleuth} (GPT-4o) & 147 & 157.62 \\
\textit{ShellSleuth-Rag} (GPT-4o) & 105 & 120.93 \\
\textit{NoFirst} (GPT-4o) & 143 & 150.68 \\
\textit{NoLast}  (GPT-4o) & 86 & 98.60 \\
\textit{NoRAG}   (GPT-4o) & 65 & 78.86 \\
GPT-4o & 66 & 82.47 \\
\midrule
\textbf{ShellSleuth} (Llama 3.1 8B) & 84 & 105.69 \\
\textit{NoFirst} (Llama 3.1 8B) & 82 & 98.62 \\
\textit{NoLast}  (Llama 3.1 8B) & 71 & 83.27 \\
\textit{NoRAG}   (Llama 3.1 8B) & 18 & 30.81 \\
Llama 3.1 8B & 5 & 12.20 \\

\bottomrule
\end{tabular}
\end{table}

\subsection{Effect of Retrieval (RAG)}
\label{subsec:rag_effect}
\textbf{Knowledge-graph retrieval vs.\ Hierarchical RAG .} On the same back-ends, knowledge-graph retrieval consistently outperforms the hierarchical RAG baseline: for GPT-4o-mini, \textbf{+32 EIM} and \textbf{+31.7 Score} (134/146.3 vs.\ 102/114.6); for GPT-4o, \textbf{+42 EIM} and \textbf{+36.69 Score} (147/157.62 vs.\ 105/120.93); and for GPT-5, +11 EIM and +6.61 Score (161/168.53 vs. 150/161.92).

This results are explained by the way the retrieval mechanism affects selection. For example, on the command "tasklist /svc", tasklist suggests Process Discovery (T1057), but the /svc flag requests service information for each process, which supports System Service Discovery (T1007). The KB names the command in its examples from T1057 so a cosine similarity retrieval leans toward this, but T1007 is a better match.

\textbf{With vs.\ without RAG.} Removing retrieval (\textit{NoRAG}) substantially degrades performance relative to full \textbf{ShellSleuth} pipeline: on GPT-4o-mini, EIM drops from 134 to 33 and Score from 146.3 to 49.11; on GPT-4o, from 147 to 65 EIM and 157.62 to 78.86; on Llama 3.1 8B, from 84 to 18 EIM and 105.69 to 30.81. Despite these results, the pipeline without Retrieval (\textit{NoRAG}) can improve \emph{raw} prompting on smaller back-ends (e.g., 4o-mini EIM 33 vs.\ 20), indicating value in the two-agent structure alone, but the major lift comes from retrieval. On major back-ends, the difference is negligible.

\begin{figure}[H]
\centering
\includegraphics[width=\linewidth]{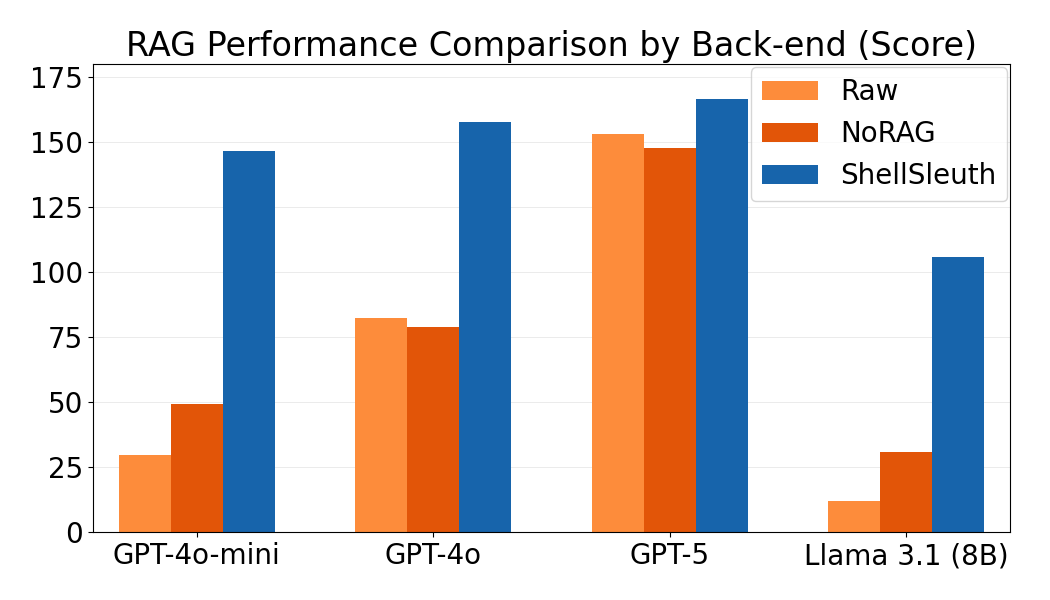}
\caption{RAG contributions across back-ends.}
\label{fig:rag_gains}
\end{figure}

\subsection{Without the First Agent (NoFirst: drop Description)}
\label{subsec:nofirst}
Removing the Description agent produces a smaller but consistent decline relative to full ShellSleuth system. For GPT-4o-mini, EIM/Score fall to \textbf{127/134.68} (from 134/146.3; $\Delta$\,=\,$-7$/\,$-11.62$). For GPT-4o, \textbf{143/150.68} (from 147/157.62; $\Delta$\,=\,$-4$/\,$-6.94$). For Llama 3.1 8B, \textbf{82/98.62} (from 84/105.69; $\Delta$\,=\,$-2$/\,$-7.07$). On GPT-5 \textbf{150/161} (from 161/169; $\Delta$\,=\,$-11$/\,$-8$). These results indicate that while high-quality semantic framing helps retrieval and downstream reasoning, the pipeline remains reasonably strong without it.

\begin{figure}[H]
\centering
\includegraphics[width=\linewidth]{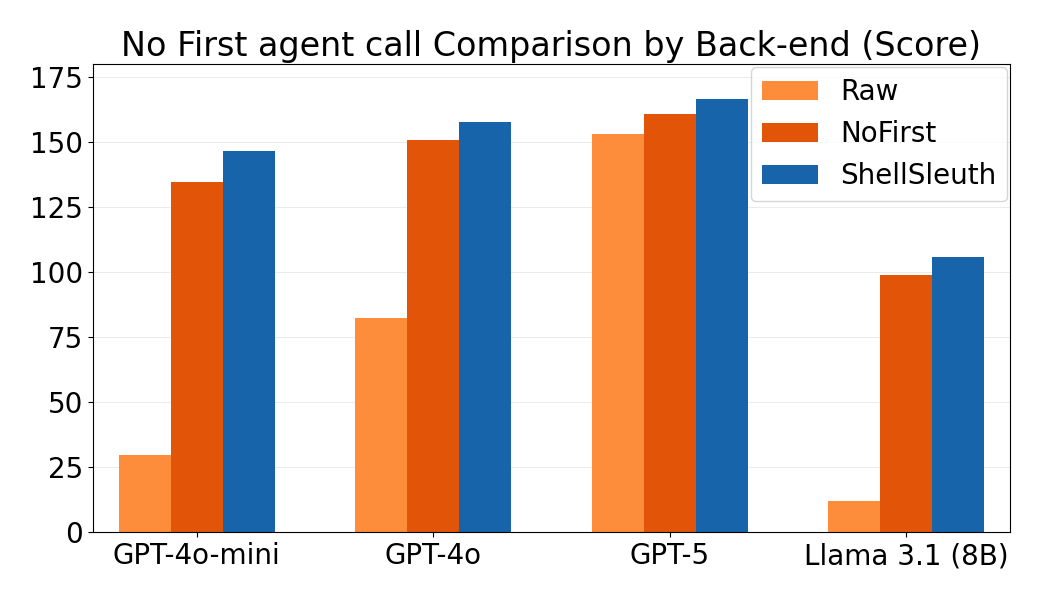}
\caption{Effect of removing the Description agent (NoFirst).}
\label{fig:nofirst}
\end{figure}

\subsection{Without the Last Agent (NoLast: drop Classification)}
\label{subsec:nolast}
Eliminating the \emph{Classification} agent causes large degradations but not total collapse in these runs. For GPT-4o, EIM/Score drop to \textbf{86/98.60} (from 147/157.62; $\Delta$\,=\,$-61$/\,$-59.02$). On GPT-4o-mini, \textbf{83/96.98} (from 134/146.3; $\Delta$\,=\,$-51$/\,$-49.32$). On Llama 3.1 8B, \textbf{71/83.27} (from 84/105.69; $\Delta$\,=\,$-13$/\,$-22.42$). For GPT-5, we observe \textbf{96/106.98}. This shows the final evidence-synthesis and tie-breaking stage is critical for turning retrieved context into precise technique assignments.

\begin{figure}[H]
\centering
\includegraphics[width=\linewidth]{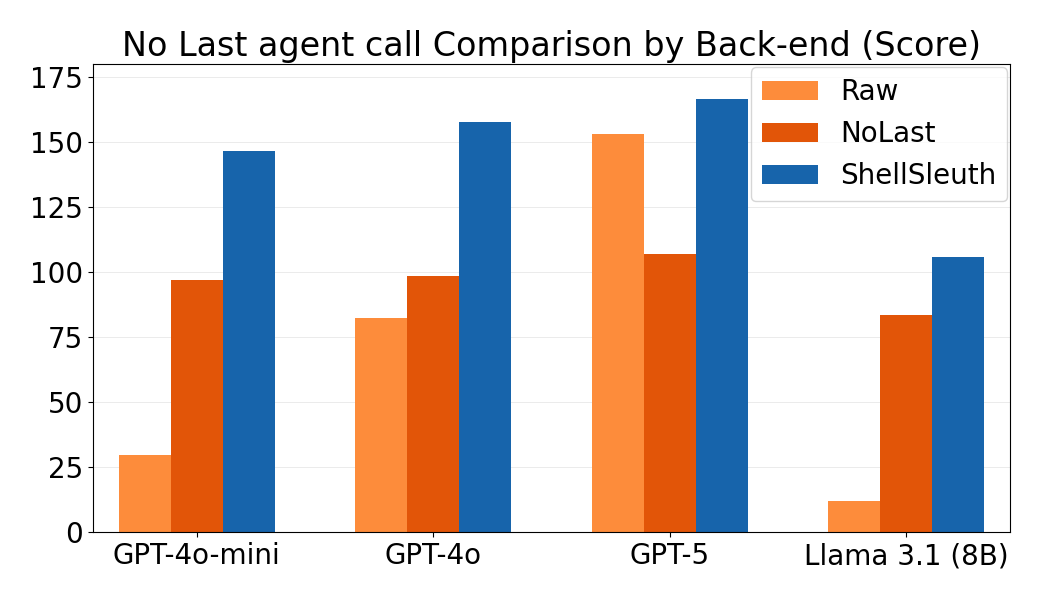}
\caption{Effect of removing the Classification agent (NoLast).}
\label{fig:nolast}
\end{figure}

\subsection{Summary of Findings}
\vspace{0pt}

\label{subsec:ablation_summary}
\begin{itemize}
    \item \textbf{RAG is the dominant driver of gains.} HippoRag2 consistently outperforms hierarchical RAG, and removing retrieval (NoRAG) causes the largest performance drops across back-ends.
    \item \textbf{Both agents matter.} Dropping the final \emph{Classification} agent (NoLast) yields much larger declines than dropping the \emph{Description} agent (NoFirst).
    \item \textbf{Model-agnostic lift.} Improvements hold across back-ends; smaller models still benefit markedly from ShellSleuth.
\end{itemize}

\section{Scoring Rule}
\label{sec:EvalScore}

\subsection{Scoring Rule}

We use graded relevance to distinguish exact matches from predictions that capture only part of the annotated behavior \cite{JarvelinKekalainen2002}. A general match (M) captures the broader behavior but lacks specificity, while a partial match (PM) captures only a limited aspect. The evaluation assigns gains of $1$, $0.66$, $0.15$, and $0$ to EIM, M, PM, and MISS, respectively.

Each prediction is matched against the annotated EIM, M, and PM sets in that order. The first matching category determines its gain; unmatched outputs receive MISS. This precedence gives each command exactly one outcome, even when annotation sets overlap.

Let $n_E$, $n_M$, and $n_P$ denote the numbers of EIM, M, and PM outcomes. The aggregate score is
\[
S=n_E+0.66n_M+0.15n_P.
\]
On the $N=200$ commands, the maximum score is $200$, and the EIM percentage is $100n_E/200$.

For example, $(n_E,n_M,n_P)=(160,7,16)$ for raw GPT-5.5 (high) and $(163,11,10)$ for ShellSleuth with the same backend. Their scores are
\[
\begin{aligned}
S_{\mathrm{raw}} &=160+0.66(7)+0.15(16)=167.02,\\
S_{\mathrm{SS}} &=163+0.66(11)+0.15(10)=171.76.
\end{aligned}
\]

\subsection{Sensitivity To Partial-Credit Weights}

To assess whether the improvement depends on the chosen weights, we keep the predictions fixed and vary the M and PM gains, denoted by $m$ and $p$, over $0\leq p\leq m \leq1$. For each backend, subtracting the raw outcome counts from the ShellSleuth counts gives
\[
\Delta S(m,p)=\Delta n_E+m\Delta n_M+p\Delta n_P.
\]
This expression is linear, so its minimum occurs at one of the three vertices $(0,0)$, $(1,0)$, or $(1,1)$. The minimum score gain is then
\[
\begin{aligned}
L=\min\{&\Delta n_E,\;\Delta n_E+\Delta n_M,\\
        &\Delta n_E+\Delta n_M+\Delta n_P\}.
\end{aligned}
\]
For GPT-5.5 (high), the count differences are $(163-160,11-7,10-16)=(3,4,-6)$, giving $\Delta S(m,p)=3+4m-6p$ and $L=\min\{3,7,1\}=1$.
Table~\ref{tab:score_weight_robustness} applies the same calculation to all six backends.

\begin{table}[tb]
\centering
\small
\setlength{\tabcolsep}{3pt}
\caption{ShellSleuth vs raw count differences and minimum aggregate score gains
$L$ over all weights satisfying $0\leq p\leq m\leq1$.}
\label{tab:score_weight_robustness}
\begin{tabular}{lrrrr}
\toprule
Backend & $\Delta n_E$ & $\Delta n_M$ & $\Delta n_P$ & $L$ \\
\midrule
Llama 3.3 70B & 107 & $-29$ & $-3$ & 75 \\
Haiku 4.5 & 64 & $-2$ & $-5$ & 57 \\
GPT-OSS-120B & 71 & 1 & $-17$ & 55 \\
Opus 4.8 & 26 & $-12$ & $-8$ & 6 \\
GPT-5 (high) & 17 & $-1$ & $-5$ & 11 \\
GPT-5.5 (high) & 3 & 4 & $-6$ & 1 \\
\bottomrule
\end{tabular}
\end{table}

All six minima are positive: ShellSleuth's observed aggregate score
exceeds its raw counterpart's for every ordered weighting in this range.

\section{Fine‑Tuning Configuration}
\label{App:FineTunnning}
For reproducibility, we document the full training configuration used in the corpus‑driven evaluation. A Gemma3 instruction model was fine‑tuned using LoRA SFT over \texttt{google/gemma‑3‑27b‑it} in bfloat16 with DeepSpeed ZeRO. We excluded records with confidence below 0.60 or a duplicate flag, leaving 46,873 command blocks. We split this pool into a 97\% training partition and a 3\% internal evaluation partition. LoRA was configured with r=32,  across all linear layers. SFT used a 4096‑token context window and ran for 2 epochs.

\section{Statistical Analysis and Robustness Checks}
\label{app:statistical-analysis}

\subsection{Inference}

Table~\ref{tab:strict-updated-results} shows higher EIM rates with ShellSleuth across all backends, with the largest gains among weaker baselines. For graded-score differences, we use 50,000 paired bootstrap resamples per backend: commands are sampled with replacement, keeping both systems’ results together. We also show two-sided paired randomization p-values over score. Although all backends show positive gains, every model shows a statistically significant gain except GPT-5.5.

\begin{table*}[t]
\centering
\small
\caption{Raw prompting vs. ShellSleuth on ShellSleuth-Bench (excluding raw-only Gemini-2.5-Flash and Llama-3.2-3B). EIM includes 95\% Wilson CIs; $\Delta$Score (ShellSleuth minus raw, out of 200) includes 95\% percentile CIs from 50,000 paired bootstrap resamples. Paired p-values are from exact two-sided randomization tests over score.}
\label{tab:strict-updated-results}
\resizebox{\textwidth}{!}{%
\begin{tabular}{lrrrrr}
\toprule
Model &
\shortstack{Raw EIM (\%)\\{[95\% CI]}} &
\shortstack{ShellSleuth EIM (\%)\\{[95\% CI]}} &
\shortstack{$\Delta$EIM\\(pp)} &
\shortstack{$\Delta$Score\\{[95\% CI]}} &
Paired $p$ \\
\midrule
Llama 3.3 70B
& 20.0 [15.0, 26.1]
& 73.5 [67.0, 79.1]
& $+53.5$
& $+87.41$ [73.24, 101.50]
& $<10^{-6}$ \\

Claude Haiku 4.5
& 45.0 [38.3, 51.9]
& 77.0 [70.7, 82.3]
& $+32.0$
& $+61.93$ [47.64, 76.46]
& $<10^{-6}$ \\

GPT-OSS-120B
& 46.5 [39.7, 53.4]
& 82.0 [76.1, 86.7]
& $+35.5$
& $+69.11$ [53.56, 84.65]
& $<10^{-6}$ \\

Claude Opus 4.8
& 69.0 [62.3, 75.0]
& 82.0 [76.1, 86.7]
& $+13.0$
& $+16.88$ [5.97, 27.92]
& 0.002849 \\

GPT-5 (high)
& 72.0 [65.4, 77.8]
& 80.5 [74.5, 85.4]
& $+8.5$
& $+15.59$ [2.88, 28.21]
& 0.011946 \\

GPT-5.5 (high)
& 80.0 [73.9, 85.0]
& 81.5 [75.5, 86.3]
& $+1.5$
& $+4.74$ [$-3.66$, 13.29]
& 0.271833 \\
\bottomrule
\end{tabular}%
}

\end{table*}

\subsection{Retrieval Coverage}

Top-$k$ retrieval coverage separates candidate recall from final top-1 adjudication and makes multi-behavior ambiguity visible. Using Llama 3.3-70B under ShellSleuth we see a near complete recall under hit@$10$. We report the results in Table \ref{tab:strict-topk}.
\begin{table}[h]
\centering
\footnotesize
\caption{Retrieval candidate coverage on the ShellSleuth Bench. "Accepted" is the union of EIM, M, and PM labels.}
\label{tab:strict-topk}
\begin{tabular}{rrrr}
\toprule
$k$ & EIM hit@$k$ & Accepted hit@$k$ \\
\midrule
1 & 147 & 151 \\
3 & 153 & 170 \\
5 & 169 & 183 \\
10 & 183 & 194\\
\bottomrule
\end{tabular}

\end{table}

\section{Inter-Annotator Agreement}
\label{app:IAA}
ShellSleuth-Bench was annotated by five independent cybersecurity practitioners. Each annotator had at least five years of professional cybersecurity experience, held an M.S./PhD degree in cybersecurity, computer science, or a closely related field, and four of them held one or more industry cybersecurity certifications.

We asked each annotator to propose a primary EIM technique for the visible command block and to give a brief justification for any alternatives they proposed for ambiguous commands. After independent annotation, disagreements were resolved through a second round in which they reviewed and discussed their results and then submitted a final vote. Some relevant statistics related to the pre-discussion round are shown in Table \ref{tab:synthetic-iaa-placeholder}.
\begin{table}[htb]
\centering
\footnotesize
\centering
\textbf{Summary}\\[2pt]
\caption{IAA report on 5 expert annotators}
\label{tab:synthetic-iaa-placeholder}
\begin{tabular}{lr}
\toprule
Items & 200 \\
Annotators per item & 5 \\
Unanimous items & 172 \\
Four-to-one items & 12 \\
Three-to-two items & 16 \\
Observed agreement & 0.928 \\
Fleiss' $\kappa$ & 0.918 \\
\bottomrule
\end{tabular}

\end{table}

\end{document}